\documentclass{WileyMSP-template}
\usepackage[backend=biber, style=numeric, sorting=none]{biblatex}
\usepackage{textcomp, gensymb}
\usepackage{xr}

\begin{document}


\title{Tunable Optical Forces in Anisotropic ENZ Pore Metamaterials}

\maketitle


\author{Atefeh Habibpourmoghadam*}
\author{Bharan Jac Benny}
\author{Thomas Herzog}
\author{Sebastian Polarz}
\author{Antonio Cal{\`a} Lesina}
\author{Giuseppe Strangi}

\dedication{}

\begin{affiliations}
Atefeh Habibpourmoghadam, Bharan Jac Benny, Antonio Cal{\`a} Lesina\\
Cluster of Excellence PhoenixD (Photonics, Optics, and Engineering \textendash{} Innovation Across Dimensions), Leibniz University Hannover, Hannover, D-30167, Germany \\
Hannover Centre for Optical Technologies, Leibniz University Hannover, Hannover, D-30167, Germany\\
Institute for Transport and Automation Technology, Leibniz University Hannover, Garbsen, D-30823, Germany \\
Email: \texttt{atefeh.habibpoor@hot.uni-hannover.de} \\

Thomas Herzog, Sebastian Polarz \\
Cluster of Excellence PhoenixD (Photonics, Optics, and Engineering \textendash{} Innovation Across Dimensions), Leibniz University Hannover, Hannover, D-30167, Germany \\
Institute of Inorganic Chemistry, Leibniz University Hannover, Callinstra${\beta}$e~3-9, 30167 Hannover, Germany

Giuseppe Strangi \\
Department of Physics, Case Western Reserve University, 2076 Adelbert Rd, Cleveland, Ohio 44106, USA \\
Department of Physics NLHT Lab - University of Calabria and CNR-NANOTEC Istituto di Nanotecnologia Rende 87036, Italy
\end{affiliations}



\begin{abstract}

Porous epsilon near zero (ENZ) metamaterials can act as light-driven sieves by trapping or repelling nanoparticles and selective molecules at the nanoscale range. Here, we present novel platforms to actively control optical forces acting on dielectric nanoparticles founded on ITO pore-based metamaterials operating in and out of their ENZ regime. In contrast to flat ENZ substrates, where optical levitation is primarily governed by optical field confinement between a nanoparticle and substrate, the porous nanostructures support formation of plasmon-modulated cavity modes as a function of incident beam properties. These modes strongly modify the optical force landscape inside and above the pores and enable tunable transitions between attractive and repulsive force regimes, while illumination wavelength, polarization, and incidence angle tune the location and stability of optical traps. Using Maxwell stress tensor calculations, we analyze the influence of the structural composition and anisotropy of the introduced metamaterial on the electrodynamic behaviour of dielectric nanoparticles. Introducing a tungsten underlayer in the substrate further modifies the balance between field confinement and optical loss, leading to modulation of trap stiffness, stability, and spectral conditions for effective force switching and tuning in the near-IR. These results establish a new design principle for optically controlled metamaterials capable of effectively reshaping the force landscape both inside and above pore structures.

\end{abstract}


\section{Introduction}

We introduce anisotropic pores dielectric metamaterials of anodic aluminum oxide (AAO) coated with indium tin oxide (ITO), a transparent conducting oxide whose real permittivity approaches zero in the epsilon near zero (ENZ) regime, as active optomechanical platforms. By offering tunable optical force landscapes, this design can unlock numerous applications such as enhanced sensing, selective screening and separation \cite{wang2026advances}, and light-controlled sieve membranes for regulating nanoparticle passage. For non-chiral particles, an axial gradient in optical intensity—or wavelength-dependent scattering forces—could exert differential forces based on differences in particle size, refractive index, or polarizability. In an open pore, an axial optical force could locally assist or oppose pressure-driven transport, changing the time particles spend inside the pore and the rate at which they pass through it. Under the same pressure gradient, this selective force could favor the transmission of one particle species over another and enrich the permeate, provided that the resulting difference in optical drift is large enough to compete with diffusion mechanism. Hence, the introduced optomechanical template can potentially serve as a nanoscale filtering membrane.
\\ Using numerical calculations for dielectric nanoparticles in air, we show that coupling between the plasmonic response of ITO and the pore cavity modes reshapes the axial optical force inside and above the structure. Under suitable illumination conditions, the force near the pore opening switches between attraction and repulsion. The pore geometry thus provides a means to control where the force acts as well as its direction. Controlling optical forces on nanoparticles remains a central problem in nanoscale optomechanics \cite{marago2013optical}. Since the first demonstrations of optical levitation \cite{ashkin1971optical}, \cite{ashkin1976optical}, a wide range of platforms has been developed to trap, manipulate, and levitate objects ranging from atoms to particles several micrometers in size. Materials with a refractive index near zero provide a distinct means of tailoring these interactions \cite{rodriguez2014electric}, \cite{liberal2017near}, \cite{mahmoud2014wave}. When the refractive index is small, the phase varies slowly across the material, and the effective wavelength can be much larger than the dimensions of the structure. These properties have motivated the use of near zero index media to control optical forces and stabilize particles near interfaces \cite{rodriguez2014electric}, \cite{liberal2017near}, \cite{mahmoud2014wave}.

The ENZ response can be engineered through subwavelength structuring \cite{gray2025building} or obtained intrinsically in materials whose real permittivity crosses zero near the screened plasma frequency \cite{wu2021epsilon}. In the latter case, the collective oscillation of free carriers is commonly described by the Drude model. Carrier density and scattering determine the spectral position and loss of the ENZ response \cite{wu2021epsilon}, \cite{fomra2024nonlinear}. Transparent conducting oxides offer a tunable materials platform, with typical carrier concentrations on the order of \(10^{20}\) to \(10^{21}\,\mathrm{cm}^{-3}\). Examples include ITO \cite{habibpourmoghadam2020photorefractive}, \cite{ray1983properties}, indium oxide and zinc oxide based materials \cite{agura2003low}, \cite{park2006effects}, and cadmium oxide based materials \cite{yu2016defects}, \cite{runnerstrom2017epsilon}. In particular, ultrathin ITO films can exhibit small real and imaginary components of the permittivity in the near infrared \cite{herzog2024oxygen}, \cite{jia2021broadband}. The ability to tune the optical response and manage absorption \cite{herzog2024oxygen} makes these films attractive for cavity designs and for optomechanical systems that rely on strong field confinement. At an ENZ interface, continuity of the normal component of the electric displacement in the absence of free surface charge can produce a large normal electric field in the low permittivity medium \cite{wu2021epsilon}. A radiating electric dipole or a polarizable nanoparticle near such an interface interacts with the field scattered by the substrate \cite{rodriguez2014electric}, \cite{mahmoud2014wave}, \cite{kiasat2023epsilon}. Under suitable conditions, the resulting repulsive interaction can counterbalance attractive forces and produce stable axial equilibrium positions \cite{kiasat2023epsilon}. This repulsion has been discussed as an optical analogue of the Meissner effect \cite{rodriguez2014electric}, \cite{tinkham2004introduction}. Thin Drude films can also support confined polaritonic ENZ modes with weak dispersion
\cite{runnerstrom2017epsilon}, \cite{newman2015ferrell}, \cite{campione2015theory},  \cite{gong2023effect}. These modes have been explored for controlling absorption, radiation, and wavefronts, as well as for electrically tunable optical devices \cite{alu2007epsilon}. Introducing pores adds a cavity-related degree of freedom to the response of a planar ITO film. The coupling of plasmonic modes at opposing interfaces has been discussed in connection with the Casimir interaction \cite{casimir1948attraction}, \cite{intravaia2007role} and in metal–insulator–metal waveguides \cite{dionne2006plasmon}. In these waveguides, coupling can split the modes into symmetric and antisymmetric branches \cite{gong2023effect}, \cite{intravaia2007role}, \cite{henkel2004coupled}. 
\\ The architecture studied here builds on a previously fabricated dielectric template with closely packed pores conformally coated by a thin ITO film \cite{herzog2024oxygen}. The high aspect ratio of the pores gives the template a uniaxial optical response and supports hyperbolic dispersion \cite{herzog2024oxygen}. The ITO coating can support polaritonic ENZ modes in the near infrared, while the finite length of each pore allows standing waves to form along its axis. How these two responses combine to determine the sign and spatial distribution of the force is the central question addressed here. The optical response of the anisotropic template depends on the incident polarization \cite{mcmillan2005transverse}, which governs how the illumination couples to its resonant modes \cite{doherty2013surface}, \cite{huang2017analytical}, \cite{lyvers2008gold}. Above the template, the field acting on the induced particle dipole contains contributions from the incident wave and the field scattered by the structure. Inside the pore, the particle also samples axial standing waves that resemble the quarter wave resonances of an open cavity \cite{fletcher2012physics}. The ITO response modifies these modes and thereby changes the forces experienced by particles at different axial positions. Changing the wavelength, polarization, or angle of incidence can alter which modes are excited and where attractive or repulsive forces occur. Tuning the ITO response across the dielectric to metallic transition further changes the balance between field confinement and dissipation, providing a means to tailor the force and potential landscapes \cite{afridi2026controlling}. We calculate optical forces on dielectric nanoparticles in air using the Maxwell stress tensor formalism \cite{kiasat2023epsilon}, \cite{jackson2021classical}, \cite{gladyshev2024fast} and finite element method (FEM) in COMSOL Multiphysics. We first establish a reference force profile near a planar ENZ film, where the response arises from the interaction of the induced particle dipole with the substrate. We then examine how the anisotropic pore geometry modifies this profile under normal and oblique incidence, and how the response depends on the optical properties of the particle. The analysis tracks changes in trapping position, potential well depth, and axial trap stiffness. We also examine how a tungsten (W) underlayer modifies optical confinement and dissipation and, in turn, the force landscape. Together, these calculations identify the conditions under which the axial force changes sign near the pore opening and show how the cavity modes redistribute the force inside the pore. The immediate result is a means of tuning nanoparticle forces through illumination and pore design. 

\section{Simulation methods}

Numerical investigations are performed for both~plain~and structured~metamaterials coated with a thin film of ITO. Numerical studies are conducted at an arbitrary selected  wavelength of $\lambda _{0}=$ 1336 nm at ENZ regime, at which, near zero imaginary part of the complex plasmon wave vector supports long distance propagation of the plasmon modes \cite{bouhelier2001plasmon}, \cite{Barnes2006surface} in the ITO thin film confined between dielectric media. In~these templates, the optical response~governs~the trapping dynamics and the optical forces exerted on small dielectric nanoparticles (diameter 20 nm). The system is illuminated by a linearly polarized plane wave with a low intensity of~I\textsubscript{0}{ = 1~mW/${\mu}$m}\textsuperscript{2}{. Homogeneous nanoparticles composed of a low-index material (polystyrene,~n ${\approx}$ 1.59, k ${\approx}$ 0) and a high-index material (silicon,~n ${\approx}$ 3.5,~k ${\approx}$ 0) are investigated~in different ENZ templates in the near-IR~regime surrounded by air, in which, formation of cavity modes in nanoscale pore volume enables strong optomechanical responses as seen in photonic crystal
nanobeam cavities \cite{monterrosas2023optomechanically}. 
\\

The numerical studies are presented for structured metamaterials consisting of an ITO thin film conformally coating the alumina host medium (Figure~\ref{fig:1}a), enabling tunable optomechanical control of the nanoparticles. The anisotropic unit cell geometry is shown in Figure~\ref{fig:1}b. The optic-axis (i.e., the long axis) of the template is oriented along the~pore axis in the axial $z$-direction. The template is formed from~subwavelength, closely spaced pores~with height~h = 1380 nm arranged in a hexagonal lattice. Each unit cell, defined with a hexagonal geometry in cross-section, is~characterized by short and long lattice periods~of 170 nm and~196, respectively. The~uniform pore structures \cite{herzog2024oxygen} have an inner radius of 35.3 nm and are~conformally coated with a 20 nm thick ITO layer. Pores created via an electrochemical anodization process, have a thickness of 42.7 nm~with respect to the lattice corner. Optomechanical forces are studied in two templates by simply assuming the underlying silicon substrate~is coated with a W thin film~of thickness 50 nm as being partially or fully oxidized during the nanotube preparation process forming a tungsten oxide (WOx\hspace{0pt}) thin layer.~With the assumption of the latter, the WOx \hspace{0pt}layer is modeled with a thickness of 15 nm.~The W thin layer was initially introduced during the fabrication stage for electrochemical conductivity purposes \cite{herzog2024oxygen} with potential application for electrical biasing the template to tune optical forces via carrier refraction effect \cite{feigenbaum2010unity} in ITO thin film. As we showed earlier, introducing W thin layer in substrate can actually modulate optical responses in near-IR region stemmed from its plasmonic response (as shown in Figure S15, \cite{herzog2024oxygen}). As a result, presence of W thin layer also contributes to modulation of optomechanical responses in the system. }
\\
For comparison, a flat ENZ (ITO) substrate is also studied formed from a thin ITO film (with a thickness of 20 nm) coating a semi-infinite alumina substrate and placed in air. Numerical results are discussed in Section S1 and are presented in Figure S1.

\section{Formation of cavity resonance modes}

\begin{figure}
\centering
  \includegraphics[width=.9\linewidth]{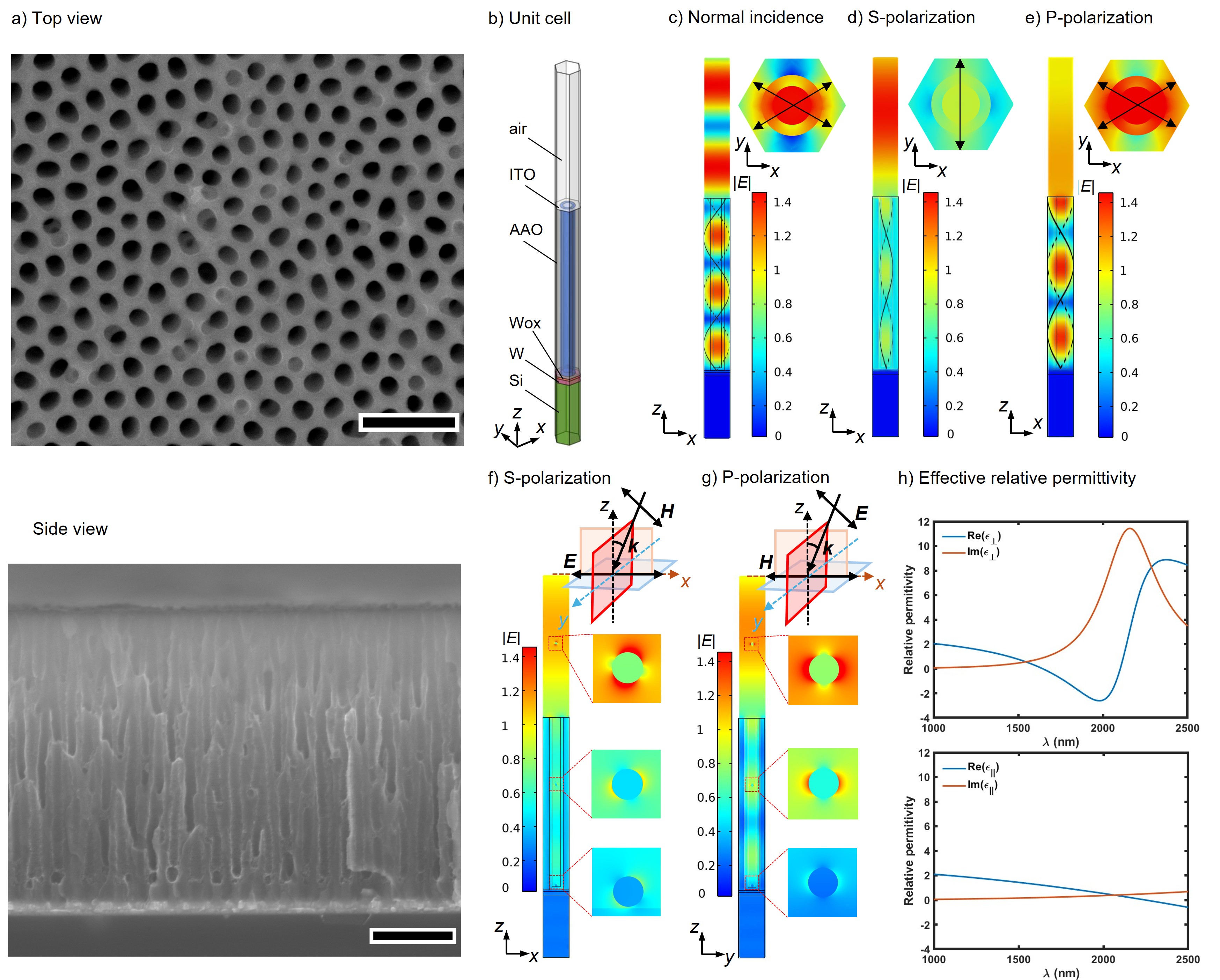}
 \caption{a) A fabricated ITO coated porous metamaterial (scale bar is 300 nm) b) the geometry unit cell with hexagonal periodicity equip with W thin layer in the substrate. Cross-sectional~views~of the optical field profiles associated~with~the cavity resonance modes in the~xz-plane and the~transverse~xy-plane in response to c)~normal incidence~and d)-e)~oblique beam incidence~at $65\degree$ for the s- and p-polarizations, respectively.~Electric dipole induced in a nanoparticle arbitrarily placed at~d = 31~nm, 850 nm, and 2000 nm (with respect to the pore baseline) in response to f)-g) the s- and p-polarized beams (at $65\degree$), respectively (without the W thin layer in the substrate). The incident wavelength is $\lambda_0$ = 1336~nm. h) In-plane and out-of-plane components of the relative permittivity obtained from~effective medium theory \cite{herzog2024oxygen}.}
  \label{fig:1}
\end{figure}

Under optical illumination, standing waves are formed inside the pore structures{,}  propagating along the optic-axis of the template. As seen from Figure~\ref{fig:1}c-e, these standing waves can resemble quarter-wave harmonics with a node at the base of the pore structure and an antinode (i.e., open node) at its top-edge. Hence, an open pore structure can act similar{ly} to an open cavity supporting formation of the quarter-wave modes, so-called cavity resonance modes, described as, 
\begin{equation}
\label{2}
k_{z,i}=\left(2i+1\right)\pi /2h
\end{equation}
where $i$ is the mode number, $k_{z,i}$ is the associated wavenumber along the z-axis, and $h$ is the height of the pore structure. In the cavity resonance modes, optical field intensity is {strongly }localized  inside the pore gaps. They can form from different orders, generally as {the }function of the effective wavenumber along the template optic-axis and the template height. At normal incidence, the maximum order of seven is observed, shown in Figure~\ref{fig:1}c, since the exposed height of template to the incident beam is maximum and comparable to the wavelength (of $\lambda _{0}=$ 1336 nm). Cavity resonance modes of the same fifth order are seen in Figure~\ref{fig:1}d-e at the oblique incidence of $\theta$ = $65\degree$ (with respect to the optic axis), regardless of the polarization of the incident beam. Numerical investigations show that the formation and order of the cavity resonance modes are primarily governed by the structural configurations and are independent of the plasmonic response of the template. This is further confirmed by the presence of weak cavity resonance modes within the ITO-free pore structures (see Figure S2 in Supporting Information).

In metallic metamaterials formed from closely packed nanostructures, plasmon modes can modulate cavity resonances depending on the incident beam polarization \cite{doherty2013surface}, \cite{huang2017analytical}, \cite{lyvers2008gold}. In the studied pore templates, plasmon excitations in the ITO thin film can locally interact with cavity resonance modes \cite{weeber2007submicrometer}. This can lead to modulation and enhancement of the optical field intensity interacting with the nanoparticles (as presented in Figure~\ref{fig:1}f-g). While, plasmon coupling of the neighbouring unit cells can additionally intensify the optical field localizations \cite{doherty2013surface} near to the top-edge and bottom side of the nanostructures.

In the designed structures, small pore size ensures strong plasmon resonance coupling inside pore volume and their coupling with the cavity modes \cite{huang2017analytical}. While, the dielectric host template supports propagation of plasmon resonances laterally and their coupling in-lattice \cite{kurokawa2007metal}. This give rise to strong reflectance in response to the normal incidence. For the s-polarized beam (with optical electric field assumed along the x-direction), the in-plane plasmon resonance and its coupling between neighbouring unit cells are very weak, occurring along the lattice short axis in the y-direction (Figure~\ref{fig:1}d). Hence, lattice shows very weak plasmonic response acting almost as an effective dielectric medium as verified in our earlier study both experimentally and numerically \cite{herzog2024oxygen}. For the p-polarized incident beam (for which the optical electric field is placed in yz-plane), the in-plane plasmon resonances and their coupling in lattice are very strong predominant along the cross-sectional unit cell long axis, i.e., the x-direction as similarly reported in Ref. \cite{herzog2025dynamic}, (Figure~\ref{fig:1}e). Strong excitation of in-plane and out-of-plane plasmon modes \cite{mcmillan2005transverse} in the ITO thin film leads to strong plasmon resonance coupling with reflectance in the template at the p-polarization. Hence, the ITO-coated pore template performs as an antenna enabling directional reflection (along normal) \cite {enoch2002metamaterial}, \cite{wu2021epsilon}. 
\\ In Figure~\ref{fig:1}h, in-plane and out-of-plane relative permittivity components are shown obtained from effective medium theory in the studied metamaterial \cite{herzog2024oxygen}. The ITO thin film permittivity is shown in Figure S1 a. At the studied wavelength of $\lambda _{0}=$ 1336 nm at ENZ regime, the real parts of the out-of-plane and in-plane permittivity are equal to Re$\left(\epsilon _{| | }\right)$ = 1.67 and Re$\left(\epsilon _{\bot }\right)$ = 1.35, with the near zero imaginary parts being equal to Im$\left(\epsilon _{| | }\right)$ = 0.11 and Im$\left(\epsilon _{\bot }\right)$ = 0.23, respectively (as reported in Figure~\ref{fig:1}h). Although Re$\left(\epsilon_{eff}\right) > 1$, we show that selective excitations of ENZ response in the ITO thin film can effectively modulate cavity modes formed inside pore structures and the localized optical field at the pore opening of the unit cell. In addition, we discuss that local tuning of optical field by controlling plasmon response of ITO results in tuning of the optomechanical forces in an unconventional procedure inside and just above the template. Near zero imaginary parts of permittivity enable the effective use of ENZ properties in the ITO-based templates. While the anisotropic optical responses provide the possibility of tuning the induced plasmonic responses locally in the template, and consequently, the optomechanical forces acting on the nanoparticles.

\section{High-degree tuning of optical forces in the porous ENZ templates}

\begin{figure}
\centering
  \includegraphics[width=.75\linewidth]{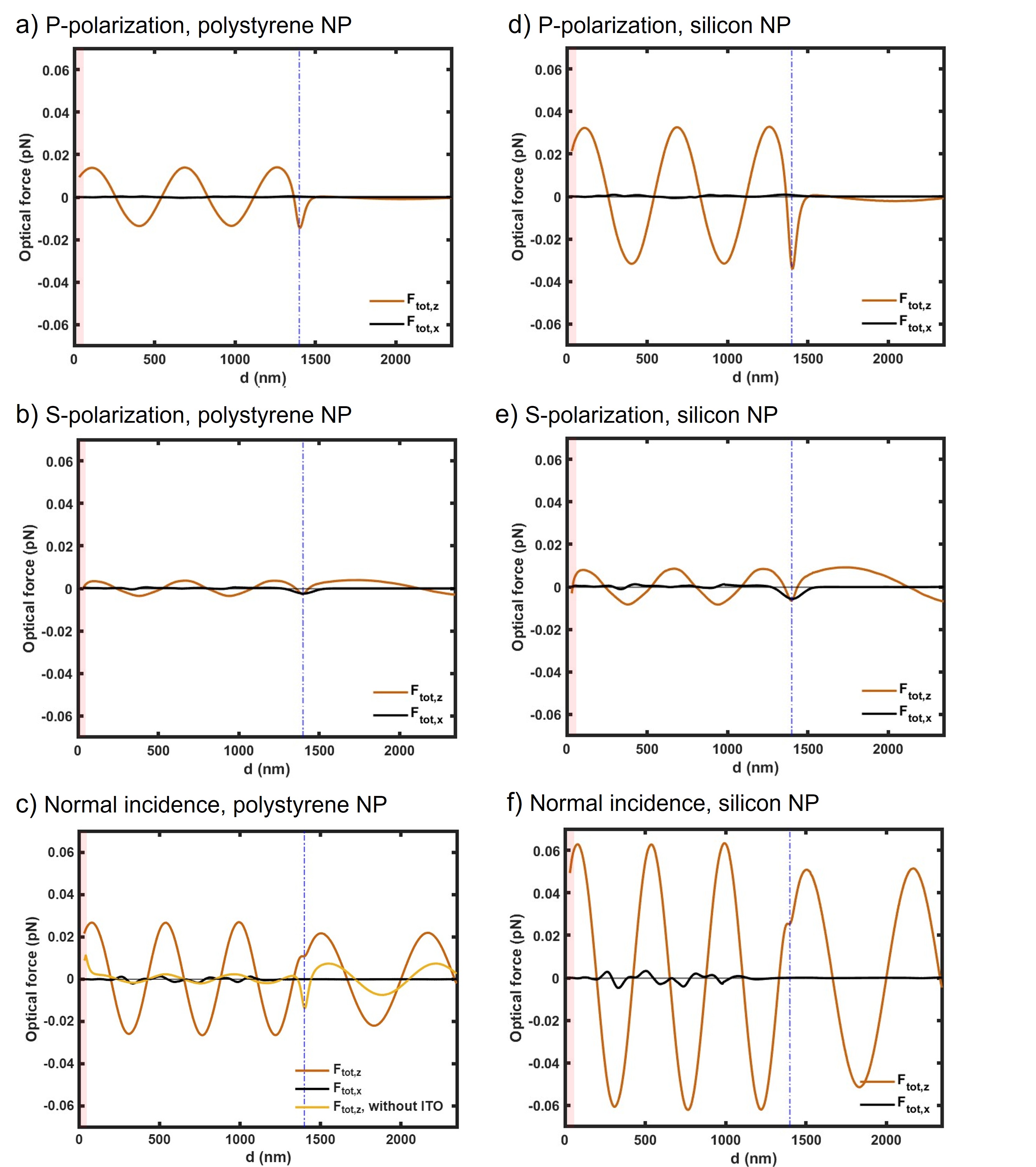}
 \caption{~Optical modulation of the optomechanical forces in the ITO-based metamaterials. The~transverse (x-)~and axial (z-)~components~of the optical forces acting on~polystyrene and silicon nanoparticles~at an oblique incidence of 65$^{\circ}$ for a) and d) the p-polarization, and b) and e) the s-polarization, and at c) and f) normal incidence, respectively. Impact of non-plasmon cavity mode formation on the axial optomechanical force is presented in the pure AAO template in c) with the yellow graph. The incident wavelength is $\lambda _{0}$ = 1336 nm. Optical levitation near the baseplate of the pore structure, driven by the intensity profile of the cavity resonance modes,~is highlighted in the light-red regions.}
  \label{fig:2}
\end{figure}

Small dielectric nanoparticles behave as optically induced electric dipoles through their interaction with the ITO-based template. When positioned above the pore structures, similar to the flat structures, the optomechanical forces acting on the nanoparticles are~primarily~governed by the interference~pattern~of the incident beam and the reflected beam at large distances, i.e.,~d {${\gg}$}{ 1400 nm. Within the nanoscale pores, however, the nanoparticles interact directly with optical cavity modes being modulated by the plasmonic response of the template. Although attractive optical forces usually dominate near plasmonic templates, we show that ENZ mode excitation in anisotropic ITO templates can produce strong optical levitation near the template boundary at normal incidence.
\\By changing the material of the nanoparticle, a comparison of the optical forces~is provided~in the ITO-coated unit cell (as introduced in Figure~\ref{fig:1}b). The numerical results are presented in Figure~\ref{fig:2} for the polystyrene and silicon~nanoparticles~in the left and right~columns, respectively.  Inside the pore structures, plasmonic excitation can give rise to the enhancement of the optical forces. As shown in Figure~\ref{fig:2}c (for normal incidence), the non-plasmonic cavity modes in the pure AAO template generate only a negligible optical force (yellow graph). Strong repulsive axial forces are obtained near the bottom of the pore at different optical configurations, dominated by the~gradient-force contributions~along the positive side of the template optic-axis (see Figure~\ref{fig:3}). This behavior can be understood from the analogy with an optical tweezers setup, where the gradient force pushes the nanoparticles toward the cavity-mode stationary centers \cite{neukirch2015nano}. In addition to the axial optical forces, negligible~transverse~optical forces are also obtained along the~}{\textit{x}}{-axis dominated inside pore volume and modulated by the scattering effects \cite{mestres2016unraveling}.
\\Nanoparticles with small size (less than 0.3576${\lambda}$) are always trapped at the periodic place of maximum optical intensity \cite{zemaneck2002simplified} regardless of their refractive index. These points are in coincidence with the antinodes of the cavity resonance modes inside the pore structure. In which, there is the dominancy of directional gradient force summing up along the positive side of the axial direction. At the termination point of the cavity modes on the top (as ended with an antinode), the symmetry of the optical forces are broken featured with sudden changes in their profiles (Figure~\ref{fig:2}). By switching optical configuration from the s- to the p-polarization, the last trap point shifts toward the border from $d$ = 1356 nm to $d$ = 1366 nm, while the trap region becomes narrower. This can be associated to the enhanced optical field localization effect as a result of strong plasmonic resonance excitations. By switching to the normal incidence (shown in Figure~\ref{fig:2}c,f), the nanoparticles get de-trapped at the terminal antinodes at border levitated by the strong optical forces. This mechanism offers a novel principle for designing active optomechanical systems. \textit{At normal incidence and for the s-polarization, the optical forces acting on different nanoparticles become repulsive across the broad domains beyond the boundary, facilitating levitation mechanisms for practical applications.} Here, the metallic response of the thin tungsten (W) layer also contributes to the force-tuning behavior.

Across all scenarios, the gradient force and total axial force exhibit similar profiles but differ in amplitude. This can be explained based on the induced polarizability within the nanoparticles, which has a tensorial form affected by the mutual interactions of the nanoparticle with the exposed anisotropic medium \cite{ivinskaya2017plasmon}. This is not apparently equal to the isotropic polarizability $\alpha _{NP}$ used in the calculation of the gradient force \cite{ivinskaya2017plasmon}. In addition, it can be concluded that inside the pore structures, there are important and competitive degrees of control for the strength and sign of the optical forces (as being attractive or repulsive), which are the plasmon excitations and the formation of the cavity resonance modes. 

The ITO-coated template is also studied in the metallic regime (at an arbitrary wavelength of $\lambda _{0}=$ 2100 nm) as presented in Figure S4 and Figure S5, Section S5.

\subsection{Optical force components and their tuning}
In the unit cells, excitations of plasmon and waveguiding modes are in analogy to the conventional MIM waveguides \cite{dionne2006plasmon} (at the limit of Re$\left(\epsilon _{ITO }\right)$ $\approx 0$ \cite{javani2016real}), eventually modulating optical forces (see Figure~\ref{fig:3}). Optical forces reported in Figure~\ref{fig:2} for the polystyrene nanoparticle are analyzed in Figure~\ref{fig:3}. In the studied cases, each optical force element is formed from three independent components. These are $F_{zz}$, $F_{zx}$, $F_{zy}$ for the total axial optical force $F_{tot,z}$ (according to the relation (8)). These components are all in the same phase in front of a flat, uniform ENZ substrate at normal incidence with no plasmon resonance. 
Since film thickness is less than 1/50 of the associated plasma wavelength \cite{campione2015theory}, induced plasmon modes on the inner and outer interfaces of the ITO thin film coating the anisotropic structure can couple and form a strong ENZ mode \cite{gong2023effect} as a function of the optical configuration. Importantly, due to the excitation of plasmon modes, the phase and amplitude of the optical force components can change selectively resulting in the sign and amplitude changes in the total optical force. In the studied optical configurations, in addition to the excitation of the longitudinal ENZ modes modulating $F_{zz}$ component, in-plane plasmonic excitations also occur within the template modulating optical responses. The signs of optical force components $F_{zx}$ and $F_{zy}$ are opposite at different optical configurations primarily supported by the formation of cavity resonance modes inside the pore structure. In which, all optical force elements maintain the same sign 
 within the plane containing the incident electric field, remaining repulsive relative to the baseline at the cavity mode node. This behavior can be tuned by altering the incident beam configuration.

\begin{figure}
\centering
  \includegraphics[width=.75\linewidth]{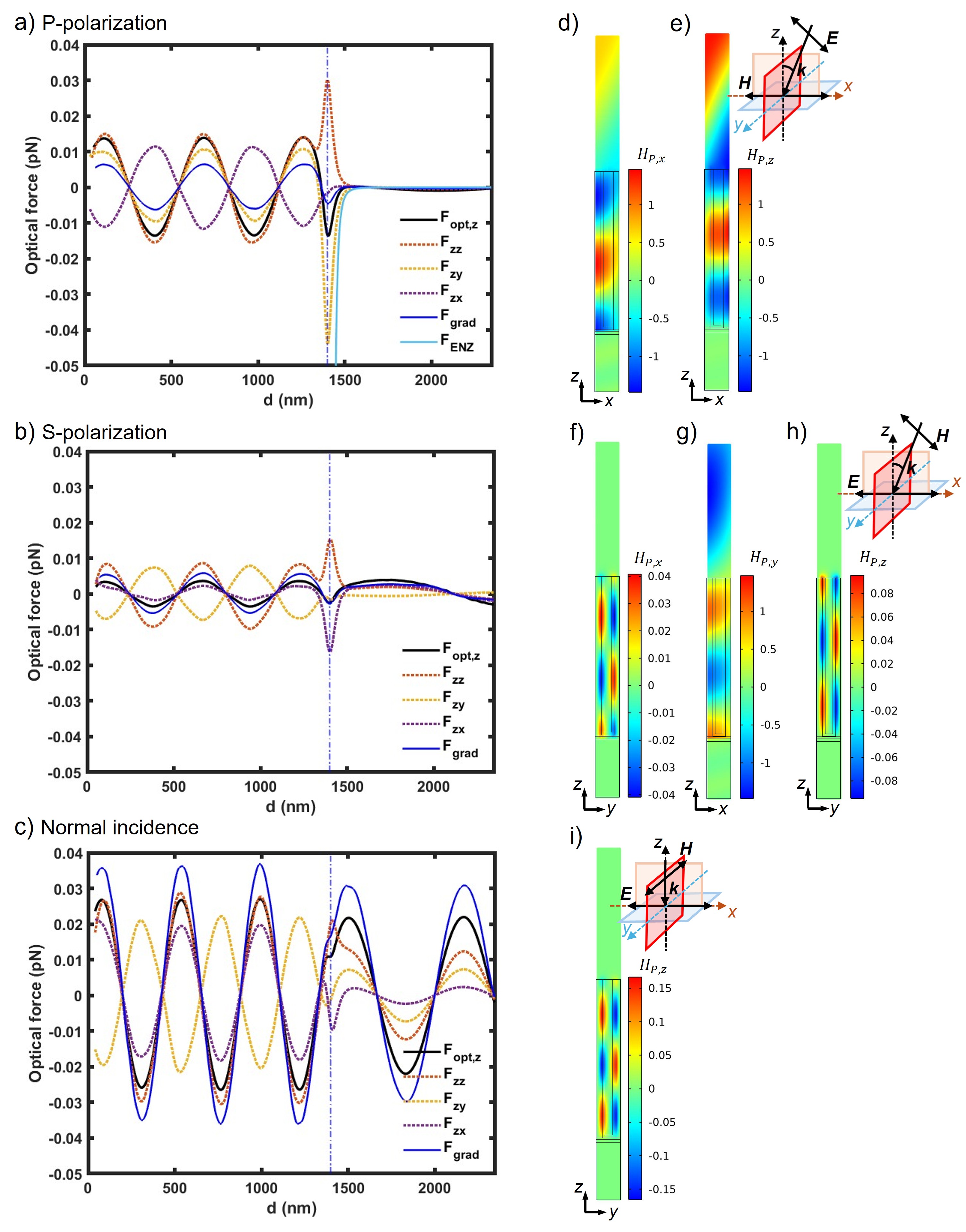}
    \caption{~Optical force components exerted on the polystyrene nanoparticle in the ITO porous metamaterial subjected to an incident beam with a) and b)~p- and s-polarizations, respectively, and c)~normal incidence.~Normalized magnetic-field intensity distributions~associated with the ENZ plasmon d)-e) and g)~low-attenuation, and f), h)-i)~high-attenuation antisymmetric modes~shown in the cross-sectional views in the unit cell, respectively.}
  \label{fig:3}
\end{figure}

Propagation of optical beam inside the structured template is defined by the wavenumber $k = n_{eff}k_{0}$ as the function of the free space wavenumber $k_{0}$, inducing propagating ENZ modes at Re$\left(\epsilon _{ITO }\right)$ $\approx 0$ \cite{campione2015theory}. At p-polarization, the angle dependent effective refractive index \cite{mcmillan2005transverse}, \cite{habibpourmoghadam2025optical} of the anisotropic template is obtained equal to $n_{eff}\left(\theta \right)${ = }1.27 + 0.05i at $\theta $ = 65$^{\circ}$. Hence, propagation of low-attenuation (less-confined) antisymmetric ENZ modes \cite{berini2009long} are supported in the volume of the ITO-based metamaterials, see Figure~\ref{fig:3}d,e. The antisymmetric plasmon ENZ modes modulates optical field components signs and magnitudes inside the pores’ volume, analog to Casimir forces modulated by the plasmon modes \cite{gong2023effect}, \cite{intravaia2007role}, \cite{henkel2004coupled}. At p-polarization, the effective plasmonic response is specified with a phase change of zero for the reflected beam, as similarly reported in flat ENZ setups \cite{kiasat2023epsilon}. In this case, the gradient force converges to the optical force (calculated using the MST approach) beyond the border in the air where the mixed terms of $F_{zx}$ and $F_{zy}$ go to zero values and $F_{zz}$ remains the only major component in  $F_{tot,z}$ (see Figure~\ref{fig:3}a). In the vicinity of the border, a total attractive force is obtained dominated by the $F_{zy}$ enhanced by the metallic response of W thin layer. Inside the pores, the terms of $F_{zx}$ and $F_{zy}$ are in opposite phase with slightly different magnitudes leading to a minor contribution in the total axial optical force in sum. Similar scenarios are seen for the s-polarization and at normal illumination. The time-averaged near-field force, $F_{ENZ}$, acting on an electric dipole in front of an ENZ substrate \cite{rodriguez2014electric}, \cite{kiasat2023epsilon} is additionally plotted for comparison in Figure~\ref{fig:3}a. At the studied wavelength, the near-field force is attractive above the pore opening because the template's plasmonic response yields a positive value for the term $Re\left(\frac{\epsilon _{eff}-1}{\epsilon _{eff}+1}\right)$ in the relation (7).

 For the s-polarized incident beam, the axial total optical force and their components are shown in Figure~\ref{fig:3}b, again compared with $F_{grad}$. At s-polarization, the effective refractive index attributed to the ordinary wave is always equal to the ordinary refractive index of $n_{o}$ = 1.17 + 0.1i \cite{mcmillan2005transverse}. As seen from Figure~\ref{fig:3}f,h (similarly seen in Figure S3 a-c for a large size pore unit cell), the template supports propagation of the negligible, high-attenuation (and highly confined) antisymmetric ENZ modes \cite{campione2015theory}, \cite{berini2009long} within the ITO thin film in the plane of optical incidence (i.e., zy). The induced ENZ mode confined within the ITO thin films is given an approximate wavenumber of $k_{ENZ} \approx in_{o}k_{inc}cos(\theta)$ at the incident angle of $\theta$ and at Re$\left(\epsilon _{ITO }\right)$ $\approx 0$ for $\omega \approx \omega_p$ \cite{campione2015theory}. In addition, a long-range antisymmetric plasmon response ($H_{P,y}$) is generated in volume propagating along the z-direction with relatively larger amplitude proportional to the out-of-plane component of the incident beam wavenumber along the ENZ modes’ propagation direction (Figure~\ref{fig:3}g). Latter together with the generation of the trivial plasmon modes in the plane of incidence contribute to the weaker optical densities residing inside the pore volume. Hence, although the template can locally support the propagation of plasmon modes, it acts overall as an effective dielectric medium \cite{herzog2024oxygen}. Consequently, emission directivity is not supported—as governed by the reflectivity as seen in Figure~\ref{fig:1}f and indicated by an induced tilted electric dipole within the nanoparticle—and a phase change of $\sim $ 180 $\degree$ occurs upon reflectance. Above the template at the border, the total axial optical force acts attractively once again, now governed by $F_{zx}$, though with reduced amplitude compared to the p-polarization condition.

At normal incidence ($n_{eff}$ = $n_{o}$), optical forces switch from attractive to repulsive (indicated by a positive sign) at the boundary because the competing influence of mixed terms decreases, allowing the $F_{zz}$ component to dominate the total axial force, shown in Figure~\ref{fig:3}c. High attenuation in-plane optical response results in the excitation of a highly confined ENZ mode \cite{campione2015theory}, \cite{berini2009long} within the ITO thin film along the z-direction (Figure~\ref{fig:3}i). Such mode induces a sign change in the mixed terms of the $F_{zx}$ and $F_{zy}$ making them all in the same direction as the $F_{zz}$ well above the template, hence, contributing constructively in the total axial optical force ($F_{opt,z}$). \textit{Unlike the other two optical configurations, the optical forces outside the template exhibit steep slopes at the trapping points, indicating the strongest trapping conditions in this region.}

\begin{figure}[h]
\centering
  \includegraphics[width=.8\linewidth]{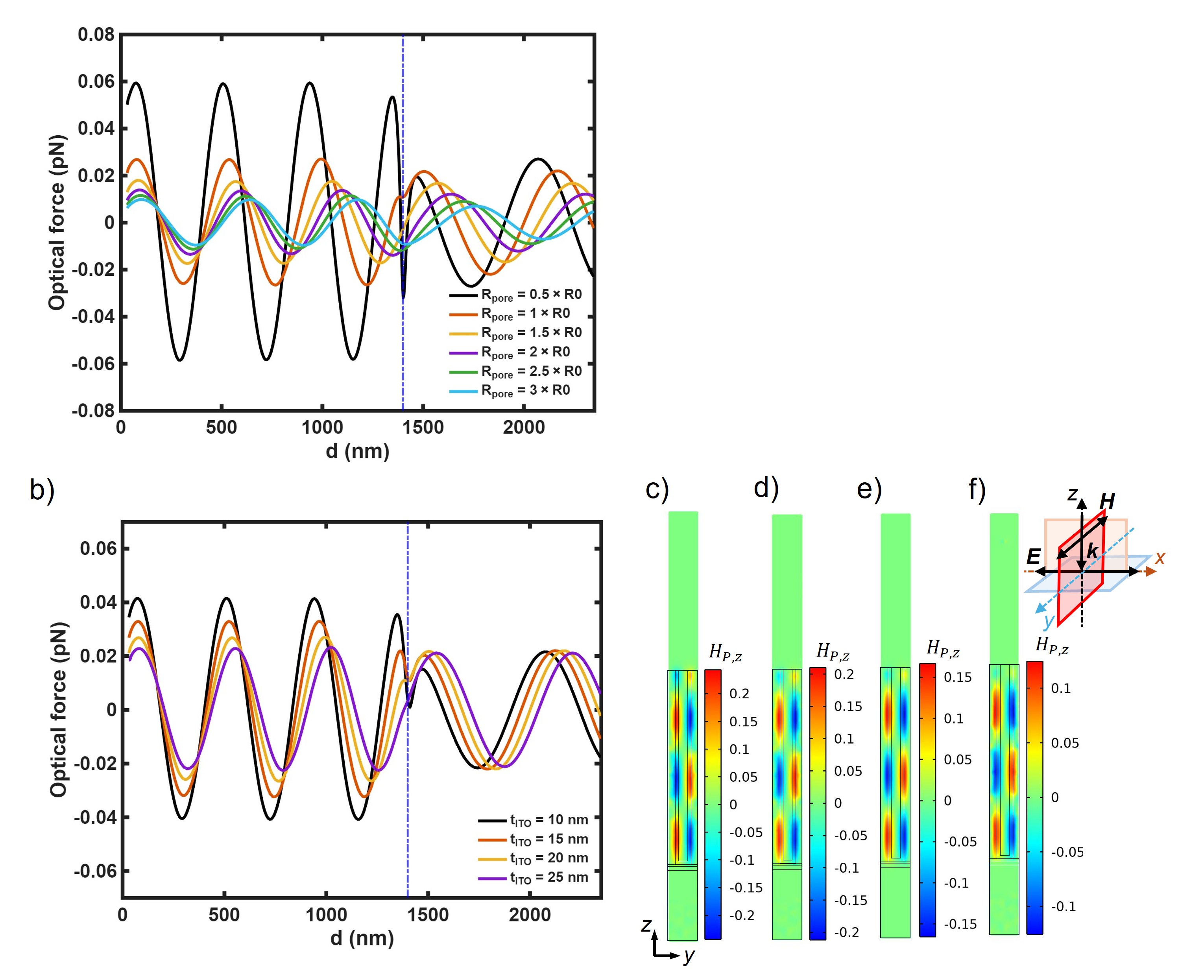}
 \caption{a) Demonstration of the ENZ mode coupling with the optical forces shown through impact of increasing pore size on the total axial optical force at normal incident. $R_{0}$ is equal to 35.3 nm equal to the pore radius in the model unit cell shown in Figure 1b. Short and long lattice periods~are also increased by the same coefficient as for the pore radius. All other dimensions in each unit cell are kept same as in the model structure. b) Impact of the ENZ mode coupling on the optical force modulations as a function of  ITO film thickness ($t_{ITO}$) in the pore metamaterial. ITO is given thickness of $t_{ITO}$ = 10 nm, 15 nm, 20 nm and 25 nm in the same unit cell shown in Figure 1b. The corresponding normalized magnetic-field intensity distributions~associated with the plasmon modes by varying the ITO film thickness are shown in c)-f), respectively. ENZ responses are investigated at the wavelength of~${\lambda}$\textsubscript{0} = 1336{ nm}.}
  \label{fig:4}
\end{figure}

\subsection{Impact of geometrical dimensions on the optical force modulation}
As presented, the introduced porous ITO templates enable precise tuning between attractive and repulsive force regimes by leveraging structural anisotropy and plasmon-modulated cavity modes. Numerical investigations also show that the total optical force scales with the pore size. By increasing the cross-sectional size of the unit cell while increasing the pore size, the optical force strength decreases monotonically. At small pore size, the plasmonic coupling effect is dominant enhancing the total optical force and the trapping strength significantly (see Figure~\ref{fig:4}a), while enabling a strong trap point at the proximity of the border-line. By increasing the pore size, the coupling effect of plasmon modes (, modulating optical cavity resonance modes) reduces in the pore volume. This is due to the decay of plasmon optical field intensity in volume, concentrated at the ENZ surface, by increasing distance from the respective surface, which is basically governed by the relation  $I=e^{-\alpha y}$, where $\alpha $ is the attenuation coefficient and $y$ is the distance away from the respective surface \cite{gong2023effect}. The same principle applies when the ITO film thickness is reduced which primarily causes generation of stronger ENZ modes and their coupling within the ITO thin film. This eventually results in significant enhancement of plasmonic response coupling with the optical force inside the pore volume, as shown in Figure~\ref{fig:4}b. Investigations are performed in the model unit cell (shown in Figure~\ref{fig:1}b) at fixed pore size of 70.6 nm. Such that the optical force scales inversely with the ITO film thickness inside the pore structure. However, since reflectance remains almost unchanged by slightly varying the ITO thickness, optical forces have almost same amplitude well above the template. Stronger plasmon response cause stronger trapping and shift of trap points toward the surface of template well above the template. This is also significant that the strong plasmonic response at small ITO film thickness (of 10 nm, shown in Figure~\ref{fig:4}c) can give rise to strong trapping near opening and inside of the pore structure at the border (see Figure~\ref{fig:4}b).

\section{Trapping regions and potential wells in the ENZ porous templates made from dielectric host}

Optical responses are studied by discarding the metallic response of the W thin layer coating the silicon substrate in the model structure introduced in Figure~\ref{fig:1}b,~thereby focusing on the single-plasmonic ENZ metamaterial based on ITO in the fully dielectric host medium.~This can be achieved by enabling the full oxidization of the W thin layer coating the silicon substrate in the fabrication stage. This leads to the substantial increase of transmittance (from T = 0.1 $\%$ to 21.4 $\%$ for p-polarization, from T = 0.1 $\%$ to 24.3 $\%$ for s-polarization and from T = 0.2 $\%$ to 50 $\%$ at normal incidence, respectively) and reduced absorption in the metamaterial (from 56.9 $\%$ to 35.6 $\%$ for p-polarization, from 31.9 $\%$ to 7.7 $\%$ for s-polarization, and from 56.8 $\%$ to 7 $\%$ at normal incidence, respectively) as it acts more like a semi-open-ended cavity. Due to unvaried pore geometrical dimensions, similar optical field distributions’ profiles are seen as before. Optical responses are shown for the polystyrene nanoparticle in Figure~\ref{fig:5}a-c and Figure S6 for $F_{opt,z}$ and $F_{opt,x}$, respectively, at ENZ wavelength of $\lambda _{0}=$ 1336 nm. 

At this scenario, the trap points are again located at the cavity-mode intensity maxima. As reported in Figure~\ref{fig:5}d, at normal incidence the first trap domain appears~closer to the bottom of the template. By switching from normal to oblique incidence, the first trap domain gets shifted from z = 199.1 nm to z = 233.5 nm for the s-polarization and to z = 267.8 nm for the p-polarization along the axial coordinate z, respectively. The optical trapping force arises from a parabolic potential energy, which can be approximated as \cite{chen2023advances},
\begin{equation}
\label{8}
U_{r}\approx -\frac{1}{2}Kr^{2}
\end{equation}
where, the trap constant $K$ determines the trapping stability. Independent of the incident beam condition, potential wells profile always show the minimum strength near to the bottom of the pore structure while growing in magnitude by increasing the distance $d$ with respect to this reference point. As a result, above the template, by increasing potential energy and decreasing trap constant, comparatively broader trap domains are obtained. This is very significant specifically at oblique incidence, where trap domains with some hundreds of nanometers in width are seen above the template. At trapping points, the associated potential wells to $F_{opt,z}$ are obtained with magnitudes beyond 0.4 $K_{B}T$ (where, $K_{B}$ is the Boltzmann constant in (Joules per Kelvin), and~$T$ is the ambient temperature in Kelvin) at the first trap point outside the pore structure at normal incident with the use of a low laser intensity of $I_{0}=$ 1 mW/${\mu}$m\textsuperscript{2}.
For a stable trapping and to overcome the thermal and Brownian forces, (which is more dominant inside the pore structures due to the plasmonic heat), the stability factor should increase to 1 $K_{B}T$ or higher \cite{ashkin1971optical}, \cite{ashkin1976optical} to achieve sufficiently long trapping times. 
This can be readily achieved in the~W-equipped design~(see Figure S7) and, for example, by adjusting the laser intensity. However, for~stable trapping, the trap spring constant is another important factor. 
As seen from Figure Figure~\ref{fig:5}d, the obtained trap spring constants are always about~two orders of magnitude higher than in a standard optical-tweezers setup \cite{mahmoud2014wave}, even at very low optical intensity. 
At the top border of template, the optical field is strongly localized and enhanced. This effectively dominates the optomechanical response of the nanoparticles and their trapping here.
For normal incidence and at the oblique incidence with p-polarization, strong trap constants of $K=$ 131.8 (fN/${\mu}$m) and 150.8 (fN/${\mu}$m) are obtained at $d$ = 1389.6 nm and $d$ = 1364 nm, respectively. 
In addition, due to the plasmonic response of the template and the additional field enhancement near the top edge under p-polarization, this trap region is slightly broader~and shifted farther away from the border~compared to the other two investigated cases.
By switching to the s-polarized beam, nanoparticles become~de-trapped at the border region by major contribution of $F_{zz}$ amplitude increase in the total axial optical force affected by significant diminished loss in the template (by 24.2 \%), demonstrating the principle of tunable trapping and release in the designed metamaterials. In comparison, in the templates equipped with the W thin layer, de-trapping of the nanoparticles can be achieved successfully at the border only by switching to the normal incidence (see Figure~\ref{fig:2}). Introducing W thin layer in substrate has a significant impact on the optomechanic response of the system for the p-polarization; As shown in Figure S7, flat trap regions are obtained just outside the template beyond the border, in which the nanoparticles are dynamically in rest, with the calculated trap constant of $K=$ 0.57 (fN/${\mu}$m) and $K=$ 192.3 (fN/${\mu}$m) for the polystyrene and the silicon, respectively. For polystyrene the width of this region is about $\Delta d=$ 170 nm increased to $\Delta d=$ 180 nm for the silicon. Above this region, by switching force to repulsive, nanoparticle can move freely since the potential switches to the positive values. 

Far from the border when there is no impact of cavity resonance modes or field localizations at the border side, optical forces are modulated sinusoidal similar to the behaviour reported in the flat ENZ template (Figure S1 f) characterized with harmonic potential wells. This behaviour is majorly governed by the sinusoidal term of the gradient force \cite{kiasat2023epsilon} being modulated by the ENZ response of the ITO since the investigated nanoparticles are very small. Depending on the incident beam, optical trapping points are formed at different distances above the template associated with different trap domains. For p-polarization, here, the trap domains are broader and are given a less strong trap constant compared with the s-polarization. This can be associated to the reduced reflectivity in the ENZ template. In $d$ {\textgreater} 1400 nm, nanoparticle can be stably trapped (Figure~\ref{fig:5}a).~In general, by increasing the refractive index of the nanoparticles (as also seen in Figure~\ref{fig:2}), the slope of the optical forces at the trap points increases significantly which indicates stronger trap constants and enhancement of the $F_{grad}$ contribution.

\begin{figure}[h]
\centering
  \includegraphics[width=.8\linewidth]{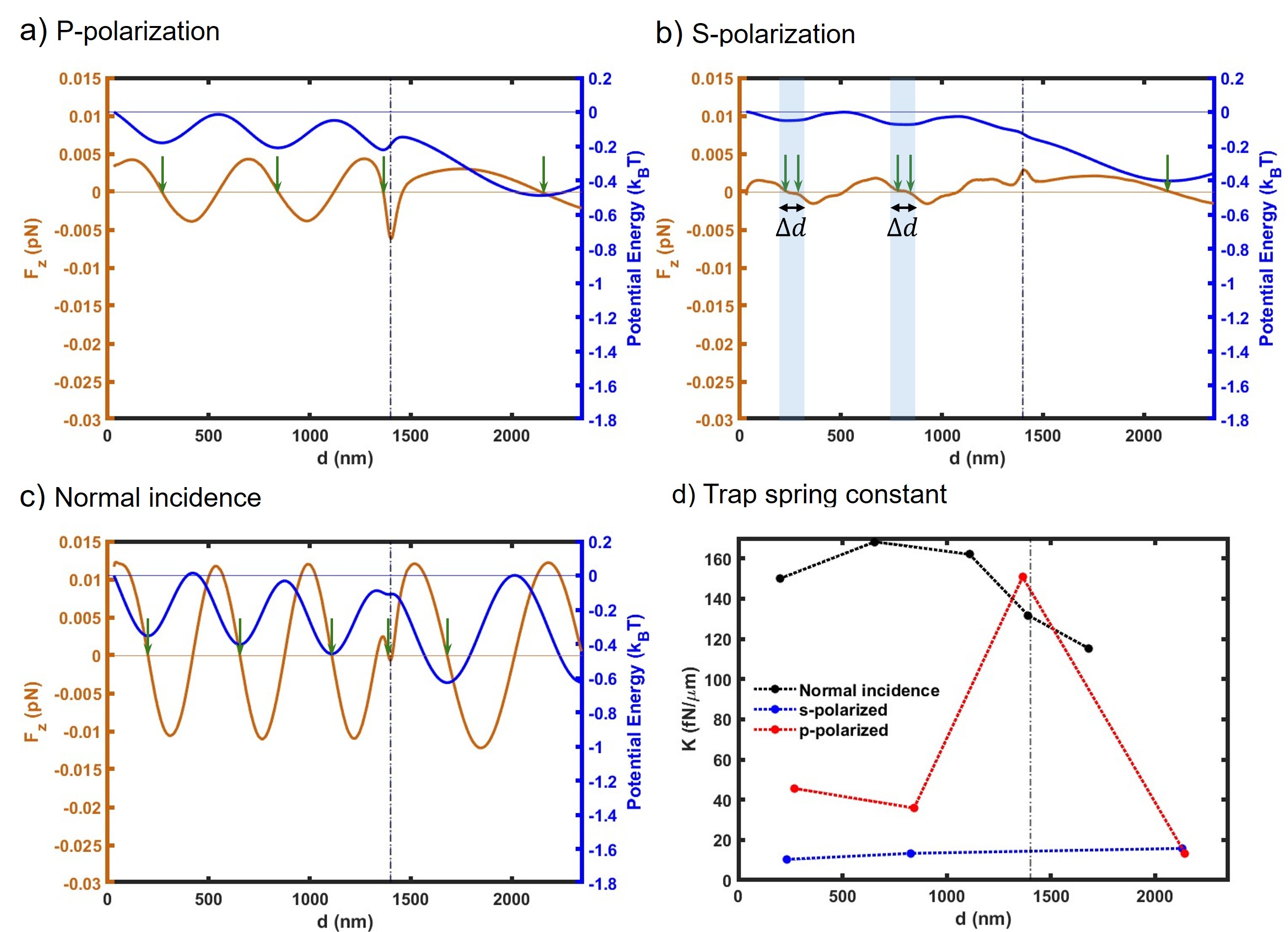}
  \caption{~\textit{z}-component~of the optical trapping force acting on the polystyrene nanoparticle and the corresponding potential energy in the semi-open-ended cavity design: a) and b) at an oblique incidence of 65$^{\circ}$ with p- and s-polarizations, respectively, and c) at normal incidence. d) Trap spring constants are shown for normal incidence (in black), and for the s- and p-polarizations at 65$^{\circ}$ (in blue and red, respectively). Trap points are indicated by~green arrows.~Trapping domains for s-polarization~are shown in light blue, formed from~closely spaced trap points.}
  \label{fig:5}
\end{figure}

\section{Conclusions}

ITO metamaterials with anisotropic structures can act as effective optical trapping and~de-trapping~systems in which optical forces, trapping locations, and their stabilities can be modulated. These templates offer a unique operating principle~rooted in their anisotropic behavior. By controlling the incident-beam polarization and the angle of incidence with respect to the template optic-axis,~dynamic tuning of optomechanics is enabled through switching between attractive to repulsive responses above the template at the ENZ regime. The numerical studies reveal the key role of~cavity resonance mode formation inside the pore structures governing the optomechanical interactions between the nanoparticles and the template. Coupling with plasmonic resonance excitations can further modulate the optical forces acting on the nanoparticles~opening new pathways for active tuning. At ENZ regime, under p-polarized illumination, the anisotropic template (designed with or without the W thin underlayer in the substrate) behaves as the effective metallic medium in which normal reflectivity is observed and attractive optical forces are always achieved~acting on dielectric nanoparticles above the template near the border. Under s-polarization illumination, when template shows negligible plasmonic excitations in the plane of optical incidence, respulsive optical forces are switched to attractive due to the metallic response of the W thin layer. Strong optical levitation of nanoparticles at the interface can be achieved under normal incidence by tuning the ITO thickness. Well beyond the ENZ domain at the metallic regime, the axial attraction dominates the optomechanical forces in the system independent of the optical configurations as expected in the conventional metallic templates.

In summary, combining the unique optical properties of the nanoscaled anisotropic metamaterials with the ITO thin films operating in the ENZ regime enables controllable excitation of ENZ modes and~full dynamic tuning of the optomechanical forces acting on dielectric nanoparticles. The novel design opens up a new dynamically tunable optomechanical platform for nanoparticles manipulations, biological and biomedical applications \cite{chin2020optical}, \cite{corsetti2021optical}.

\section{Theory and numerical approach}

\subsection{Theoretical descriptions of optical forces acting on small nanoparticles}

Total optomechanical force is generally formed from the gradient force and the scattering force \cite{marago2013optical}. In a surrounding medium of air, the gradient force can be calculated from the simplified relation of \cite{jones2015optical},
\begin{equation}
\label{3}
F_{grad}\left(x,y,z\right)=\frac{1}{2{\epsilon _{0}}c_{0}}Re\left(\alpha _{NP}\right)\nabla I\left(x,y,z\right)
\end{equation}
above a reflective (such as an ENZ-) surface \cite{kiasat2023epsilon} or in a neutral system (in the absence of plasmonic response) subjected to a standing wave. Where, $\epsilon _{0}$ and $c_{0}$ are the permittivity and the speed of light in the free space, respectively, $I$ is the optical intensity as a function of the coordinate system and $\alpha _{NP}$ is the nanoparticle complex polarizability induced by the total optical field defined as,
\begin{equation}
\label{4}
\alpha _{NP}=\frac{\alpha _{0}}{1-i\left(\alpha _{0}k_{0}^{3}/6\pi \epsilon _{0}\right)}
\end{equation}
where $\alpha _{0}$ is the static polarizability of the nanoparticle and $k_{0}=2\pi /\lambda _{0}$ is the wavenumber in the free space. In which, for a spherical nanoparticle with refractive index of $n$, $\alpha _{0}$ can be obtained from the Clausius-Mossotti relation for the static field as \cite{jackson2021classical},
\begin{equation}
\label{5}
\alpha _{0}=3\left(\frac{n^{2}-1}{n^{2}+2}\right)\left(\frac{4\pi \epsilon _{0}R^{3}}{3}\right)
\end{equation}
The above relation can be interpreted as the product of the nanoparticle volume $V=\left(\frac{4\pi \epsilon _{0}R^{3}}{3}\right)$ by the far-field Mie scattering amplitude associated to the induced electric dipole moment within the nanoparticle \cite{moskalensky2021point}. Hence, the sign of the $F_{grad}$ is determined only from the gradient of intensity. The scattering force is defined as, 
\begin{equation}
\label{6}
F_{scat}\left(x,y,z\right)=\frac{1}{c}\sigma _{ext}I\left(x,y,z\right)
\end{equation}
where, $\sigma _{ext}=\left(k_{0}/\epsilon _{0}\right)Im\left(\alpha _{NP}\right)$ is the extinction cross-section defined as the summation of the absorption and scattering. In the studied template, the $F_{scat}$ is always negligible with some  orders of magnitude lower than the $F_{grad}$  which makes the system ideal for the optical confinement and small nanoparticles trapping \cite{kleine2025wavefront}. Hence, the electrodynamic of the system is driven by $F_{grad}$, as shown for the Rayleigh nanoparticles \cite{harada1996radiation}, \cite{zemaneck2002simplified}, \cite{zemaneck1998optical} (specified with a radius of $r\leq \lambda _{0}/(20n)$). 

The near-field force {arising} from the interaction of the nanoparticle with the template is significant only at very close distances above the template (i.e., $d\ll \lambda _{0}$). In general, the time-averaged near-field force stemmed from the plasmonic response of the template acting on a Rayleigh nanoparticle, can be approximated as \cite{rodriguez2014electric},
\begin{equation}
\label{7}
F_{ENZ}\left(z\right)=-\frac{9}{512\pi ^{4}c}Re\left(\frac{\epsilon _{eff}-1}{\epsilon _{eff}+1}\right)\left(\frac{h}{\lambda _{0}}\right)^{4}P_{rad}
\end{equation}
with an induced electric dipole $\mathrm{p}$ and a radiating power of $\mathrm{P}_{\mathrm{rad}}=\frac{4\pi ^{3}\mathrm{c}}{3\epsilon _{0}\lambda _{0}^{4}}\left|  \mathrm{p}\right|  ^{2}$ in the free space. 
For the anisotropic template, the effective relative permittivity $\epsilon _{\mathrm{eff}}$ can be obtained from the {permittivity tensor as ${\epsilon}$}\textsubscript{ij}{ = ${\epsilon}$}\textsubscript{${\bot}$}{${\delta}$}\textsubscript{ij}{ + ${\epsilon}$}\textsubscript{a}{n}\textsubscript{i}{n}\textsubscript{j}{, where, ${\delta}$}\textsubscript{ij}{ is the unitary matrix and ${\epsilon}$}\textsubscript{a}{ is the dielectric anisotropy defined as ${\epsilon}$}\textsubscript{a}{ = ${\epsilon}$}\textsubscript{${\parallel}$}{ - ${\epsilon}$}\textsubscript{${\bot}$}{ and, ${\epsilon}$}\textsubscript{${\parallel}$}{ and ${\epsilon}$}\textsubscript{${\bot}$}{ are the template parallel and perpendicular dielectric permittivity with respect to the optic-axis, respectively, and n is a unit vector along the k vector. 
The n components, n}\textsubscript{i,j}{, can be obtained based on the tilt and azimuth angle ${\theta}$ and ${\phi}$ as n = (n}\textsubscript{x}{, n}\textsubscript{y}{, n}\textsubscript{z}{) = (sin${\theta}$cos${\phi}$, sin${\theta}$sin${\phi}$, cos${\theta}$)} 
\cite{habibpourmoghadam2024numerical}. For normal incidence, {the permittivity tensor can be simplified as ${\epsilon}$ = {[}${\epsilon}$}\textsubscript{x}{, 0, 0; 0, ${\epsilon}$}\textsubscript{y}{, 0; 0, 0, ${\epsilon}$}\textsubscript{z}{{]}, where  ${\epsilon}$}\textsubscript{x}{ = ${\epsilon}$}\textsubscript{y}{ = ${\epsilon}$}\textsubscript{${\bot}$}{ and ${\epsilon}$}\textsubscript{z}{ = ${\epsilon}$}\textsubscript{${\parallel}$}{, resulting in }$\epsilon _{\mathrm{eff}}$ = $\epsilon _{\bot }$. {At oblique incidence, larger values approaching~${\epsilon}$}\textsubscript{${\parallel}$}{\hspace{0pt}~can be obtained.}

\subsection{Numerical methods of calculating optical forces}

Interaction of dielectric nanoparticles with ITO plain substrate and structured ITO metamaterials are studied via FEM simulations in COMSOL Multiphysics (version 5.6) based on the full electromagnetic calculations. By applying MST, the optical forces are calculated in 3D for a monochromatic plane wave illumination as the function of particle distance $d$ with respect to the template baseplate. This is positioned at the ENZ interface with air for the plain structure and at the bottom of the pore structures, at the interface of ITO thin film with the beneath oxide layer (i.e., WOx), for the structured one. Here, the calculations are performed in Cartesian (x,y,z) coordinate system. The origin of the coordinate system is placed at the baseplate as the normal axis is always directed along the positive direction of the \textit{z}-axis. 

Similar to the method described in \cite{kiasat2023epsilon}, the optical forces are evaluated by integrating the MST over the surfaces of a cube enclosing the nanoparticle with the edge sizes being slightly (few nm) larger than the size of the nanoparticles, as \cite{jackson2021classical}, \cite{gladyshev2024fast},
\begin{equation}
\label{9}
F=\oint _{S}T.nds
\end{equation}
Where, $n$ is the normal vector to the surfaces of  the cube. For the nanoparticle in air, the Maxwell’s stress tensor $\hat{T}$ is defined as,
\begin{equation}
\label{10}
\hat{T}=\epsilon _{0}E\otimes E+\mu _{0}H\otimes H-\frac{1}{2}\left(\epsilon _{0}EE+\mu _{0}HH\right)\hat{I}
\end{equation}
As introduced earlier, $\epsilon _{0}$ and $\mu _{0}$ being the free space permittivity and permeability, respectively, and $E$ and $H$ being the optical electric field and magnetic field, respectively, and $\hat{I}$ is the unitary tensor. Magnetic field can be converted to the electric field by using the relation $H=E/\eta _{0}$, where $\eta _{0}$ is the free space impedance.

The MST approach accounts for the total electric field and magnetic field which universally include the incident field, the scattered field by the nanoparticle, together with all the back-reflected fields by the template or the surrounding walls. In the case of investigating nanoparticles inside the pore structures, interactions of the nanoparticles with the cavity resonance mode fields modulated by excitation of the plasmon modes are investigated thoroughly.  

\

\medskip
\textbf{Supporting Information} \par 
Supporting Information is available.

\

\medskip
\textbf{Acknowledgements} \par 
We acknowledge the Deutsche Forschungsgemeinschaft (DFG, German Research Foundation) under Germany’s Excellence Strategy within the Cluster of Excellence PhoenixD (EXC 2122, Project ID 390833453). G.S. acknowledges the support by the U.S. National Science Foundation (NSF) through the Early-concept Grants for Exploratory Research (EAGER) project (Award No. 2500189).

\medskip

%

\printbibliography

\setcounter{section}{0}
\setcounter{subsection}{0}
\setcounter{subsubsection}{0}
\setcounter{figure}{0}
\setcounter{table}{0}
\setcounter{equation}{0}

\begin{refsection}


\title{Supporting Information\\[2em]{Tunable Optical Forces in Anisotropic ENZ Pore Metamaterials} }

\maketitle

\renewcommand{\thefigure}{S\arabic{figure}}
\setcounter{figure}{0}


\author{Atefeh Habibpourmoghadam*}
\author{Bharan Jac Benny}
\author{Thomas Herzog} 
\author{Sebastian Polarz}
\author{Antonio Cal{\`a} Lesina}
\author{Giuseppe Strangi}

\dedication{}

\begin{affiliations}
Atefeh Habibpourmoghadam, Bharan Jac Benny, Antonio Cal{\`a} Lesina\\
Cluster of Excellence PhoenixD (Photonics, Optics, and Engineering \textendash{} Innovation Across Disciplines), Leibniz University Hannover, Hannover, D-30167, Germany \\
Hannover Centre for Optical Technologies, Leibniz University Hannover, Hannover, D-30167, Germany\\
Institute for Transport and Automation Technology, Leibniz University Hannover, Garbsen, D-30823, Germany \\
Email: \texttt{atefeh.habibpoor@hot.uni-hannover.de} \\

Thomas Herzog, Sebastian Polarz \\
Cluster of Excellence PhoenixD (Photonics, Optics, and Engineering \textendash{} Innovation Across Disciplines), Leibniz University Hannover, Hannover, D-30167, Germany \\
Institute of Inorganic Chemistry, Leibniz University Hannover, Callinstra\textendash{}ze 3--9, 30167 Hannover, Germany

Giuseppe Strangi \\
Department of Physics, Case Western Reserve University, 2076 Adelbert Rd, Cleveland, Ohio 44106, USA \\
Department of Physics NLHT Lab - University of Calabria and CNR-NANOTEC Istituto di Nanotecnologia Rende 87036, Italy
\end{affiliations}


\section{Optical forces in ENZ flat surface}

In ENZ materials, optical levitation of electric dipoles can be achieved \cite{rodriguez2014electric}, \cite{kiasat2023epsilon}. In ITO thin films (nanolayers), real and imaginary parts of permittivity can desirably approach zero values at ENZ wavelengths in the near-IR regime. Permittivity data are presented in {Figure S1 a} for an ITO (unstructured) thin film annealed in H2/Ar sample \cite{herzog2024oxygen}. At ENZ regime, real and imaginary part of ITO refractive index are close to zero{, n }${\approx}${ 0.47 and~k }${\approx}$ {0.4 at the wavelength of }$\lambda _{0}=${ 1336 nm. Near zero k ensures} low-loss optical responses in the templates. In the ENZ range, flat ITO nanolayer can support excitation of plasmon resonances associated with the collective oscillation of charges, which can manifest as ENZ modes \cite{campione2015theory} at specific conditions. As indicated by the absorption profile in Figure S1 b (obtained at $\lambda _{0}=$ 1336 nm), multiple plasmon resonances can be launched into the flat thin film at different incident angles, most importantly around $30\degree$ and $60\degree$ (with respect to the normal direction to the film surface), where, a strong plasmon excitation is obtained at the incident angle of $\sim$ $30\degree$. The associated dispersion profile of this mode (at $30\degree$) is shown in Figure S1 c at the wavelength range of 300 nm - 2000 nm, which is located on the left side of the light line. Hence, such plasmon modes are radiative in flat substrates and can be excited from free space directly \cite{campione2015theory} as indicated in Figure S1 d.

\begin{figure}[h]
\centering
  \includegraphics[width=.6\linewidth]{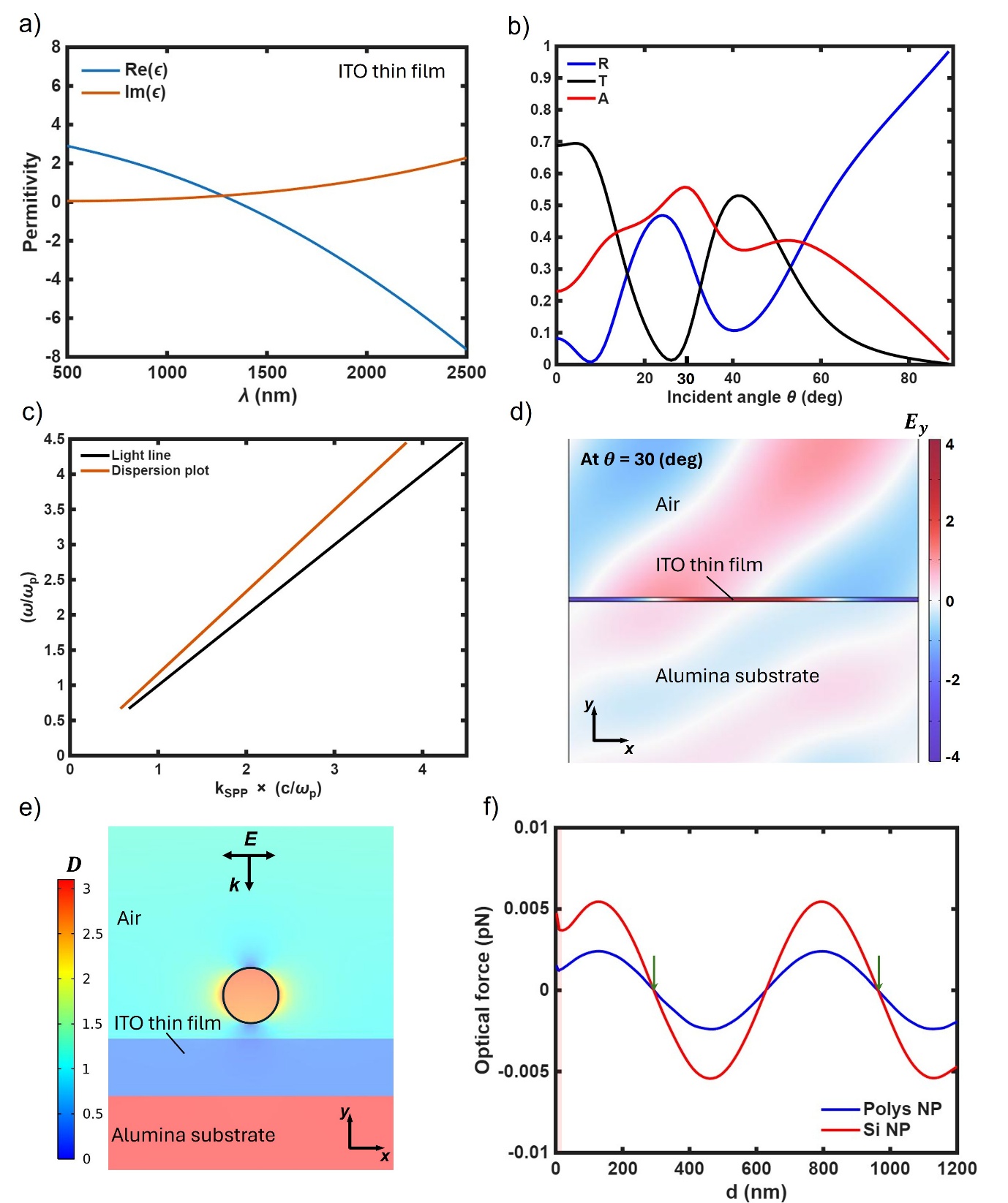}
 \caption{a)~The real and imaginary part of the permittivity of the ITO thin film in H2/Ar annealed samples used in calculation of the template effective permittivity based on the effective medium theory \cite{herzog2024oxygen}. b) Optical responses, c) dispersion profile, and d) excitation of a radiative plasmon mode in the semi-infinite alumina substrate coated with the ITO thin film at the incident angle of $\theta $ = $30\degree$, respectively. e) Electric dipole induced in a silicon nanoparticle in front of the ENZ flat substrate under normal beam incidence. The colorbar shows the normalized~electric displacement field magnitude. And f) the associated total optical force acting on~spherical low- and high-index nanoparticles~of polystyrene (in blue) and silicon (in red), respectively, as a function of the edge-to-edge distance,~d, from the ENZ flat surface~in air. Trap points in e) are shown by~green arrows.}
  \label{fig:S1}
\end{figure}

In the studied scheme, the electromagnetic interaction of the nanoparticles with the ENZ platforms can be accurately described by the electric dipole approximation \cite{kiasat2023epsilon} due to the very small size of nanoparticles. In Figure S1 e, induced electric dipole within the silicon nanoparticle is shown in front of the ENZ interface subjected to the normal beam incidence. Here, total optical field interacting with the nanoparticle is formed from the incidence optical electric field ($E_{0}$) plus the back-reflected electric-dipole field (scattered by the nanoparticle itself) from the ENZ interface, which additionally modifies the induced polarization within the nanoparticle \cite{petrov2016surface}. 

Optical forces are evaluated by employing the MST approach \cite{kiasat2023epsilon}, \cite{jackson2021classical}, \cite{gladyshev2024fast}, as introduced in the Section 7. In Figure S1 f, a comparison of the total optical force is provided for the two types of nanoparticles (with different materials) in front of ENZ flat surface as a function of the edge-to-edge distance from the ENZ interface, $d$. At normal incidence, plasmonic resonance excitation is not supported in the ITO thin film (see Figure S1 b) similar to in semi-infinite ENZ substrates, in which, repulsive optical forces are obtained near the ENZ surface. This effect is generally associated to the prohibition of free charges accumulation inside ENZ bulk materials or at their boundaries \cite{rodriguez2014electric}. In the flat substrate, uniform modulations of optical responses are seen characterized with sinusoidal profiles together with a sequence of trapping points (at which both the conditions of approaching zero-values and negative slope for optical force profiles are fulfilled, simultaneously).  At the trap points, nanoparticles are at their stable equilibrium positions. However, in the vicinity of the trap points, they can undergo linear harmonic oscillations around the equilibrium positions. There, the optical force can be approximately described by the Hookean trapping relation \cite{chen2023advances}, \cite{sun2024tunable}, \cite{lehmuskero2015laser}, as,
\begin{equation}
\label{1}
F_{opt}\approx -Kr
\end{equation}
where, $K$ is the trap spring constant (so-called trapping stiffness) and $r$ is the particle displacement from the trap point which can take place along any of the \textit{x}-, \textit{y}-, or \textit{z}-direction. Latter is equal to $d$ for optical forces acting axially.  As the above relation indicates, the trap spring constant is, in fact, the slope of the trapping force over the linear region of the harmonic oscillation. The trap spring constants for polystyrene and silicon are calculated to be equal to 22.4 (fN/${\mu}$m) and 51.9 (fN/${\mu}$m), respectively, at the first and same trapping point of 296 nm. Hence, nanoparticles with a larger refractive index are trapped more strongly. 

Near the ENZ interface (shown as a red-highlighted region in Figure S1 f), particles with higher refractive indices experience stronger repulsion and optical levitation. Similar behaviour is earlier reported by Y. Kiasat, et. al \cite{kiasat2023epsilon} for electrodynamic behaviour of small dielectric nanoparticles in front of ENZ medium in water, and validated by using three different approaches of Dipole Approximation, Wave Optics simulations in  COMSOL, and Transition (T-) Matrix. We show that in the designed anisotropic templates, optical levitation of nanoparticles is basically modulated by plasmonic response excitations in the ITO thin film coating the porous templates despite the governing mechanism for optical levitation in isotropic ENZ metamaterials under normal optical excitations. Numerical findings indicate that the porous ENZ metamaterials support plasmonic and cavity resonance modes not possible in flat films, strongly affecting nanoparticle manipulation. 

\section{Excitation of ENZ modes in the anisotropic pore metamaterial}

In an anisotropic template, the incident electromagnetic wave decomposes into ordinary and extraordinary components that experience different reflectances depending on their polarization and angle of incidence relative to the template optic axis \cite{mcmillan2005transverse}. For the s-polarized illumination, poynting vector is parallel to the wavevector \cite{kleman2003soft}. However, for the p-polarized light, the walk-off angle $\Delta\theta$ between poynting vector and the wavevector can be obtained from \cite{fleck1983beam},

\begin{equation}
\label{1}
\Delta\theta = - \frac{(\frac{n_{o}^2}{n_{e}^2}-1)\tan(\theta)}{(1+\frac{n_{o}^2}{n_{e}^2}\tan^2(\theta))}
\end{equation}

where, $n_{e}$ and $n_{o}$ are the out-of-plane (i.e., extraordinary) and in-plane (i.e., ordinary) refractive index, respectively, and $\theta$ is the beam incident angle with respect to the template optic-axis. At the given wavelength of $\lambda _{0}=$ 1336 nm, the effective values of $n_{e}$ = 1.27 + 0.05i and $n_{o}$ = 1.17 + 0.1i are obtained in the studied template, respectively. Hence, at the incident angle of $\theta$ = 65$^{\circ}$, the walk-off angle $\Delta\theta$ is obtained about $4\degree$ reducing the effective angle between the poynting vector and the optic-axis. Similar in flat ITO thin film coating alumina substrate (Figure S1), approaching the excitation angle to $\sim$ $30 \degree$ with respect to the normal to the ITO surface, supports strong plasmon modes generation and propagation \cite{aftab2024surface},  \cite{ruiz2020wavelength} appearing as ENZ modes \cite{javani2016real}.

\section{Formation of optical cavity resonance modes in the dielectric template}
Formation of optical cavity resonance modes in the dielectric template without introducing ITO thin film coating and W thin layer in the silicon substrate is shown in Figure S2.

\begin{figure}[h]
\centering
  \includegraphics[width=.35\linewidth]{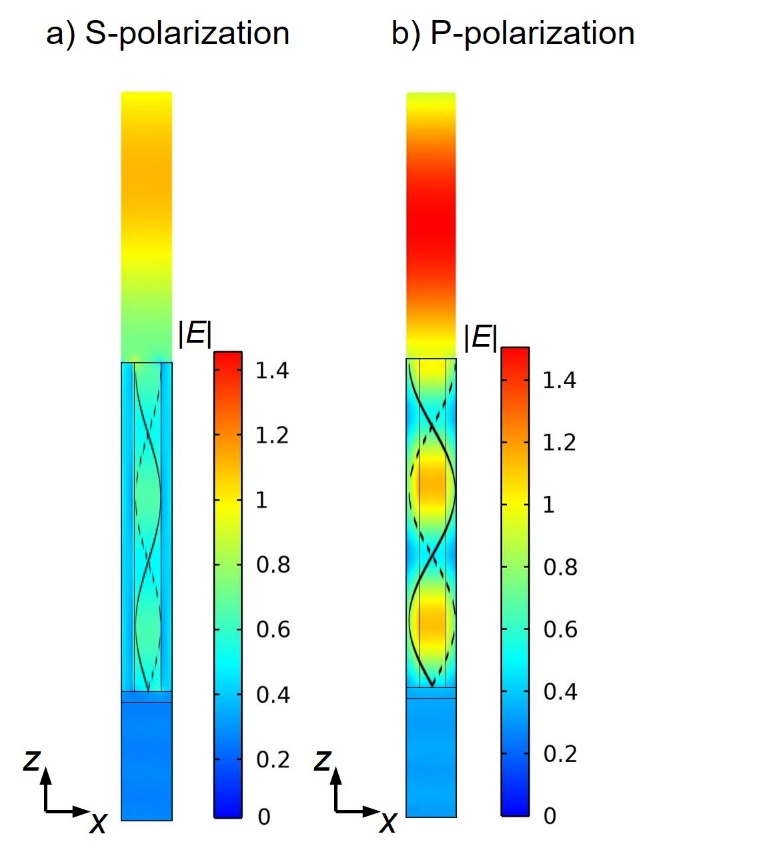}
  \caption{ Optical cavity resonance modes induced in the dielectric template. Cross-sectional view of the optical field profiles in the \textit{xz}-plane in response to a) s- b) p-polarized beam under oblique incidence of 65 deg, respectively.  Incident beam is given a wavelength of $\lambda _{0}$ = 1336 nm. }
  \label{fig:S2}
\end{figure}

\section{Formation of antisymmetric ENZ modes in the large pore unit cell}
Formations of antisymmetric ENZ modes in a large hexagonal unit cell with an inner pore size of 350 nm, and
short and long lattice periods of 433.5 nm and 499.8, respectively, are shown in Figure S3. All other dimensions are kept same as the model structure introduced in Figure 1b.

\begin{figure}[h]
\centering
  \includegraphics[width=.4\linewidth]{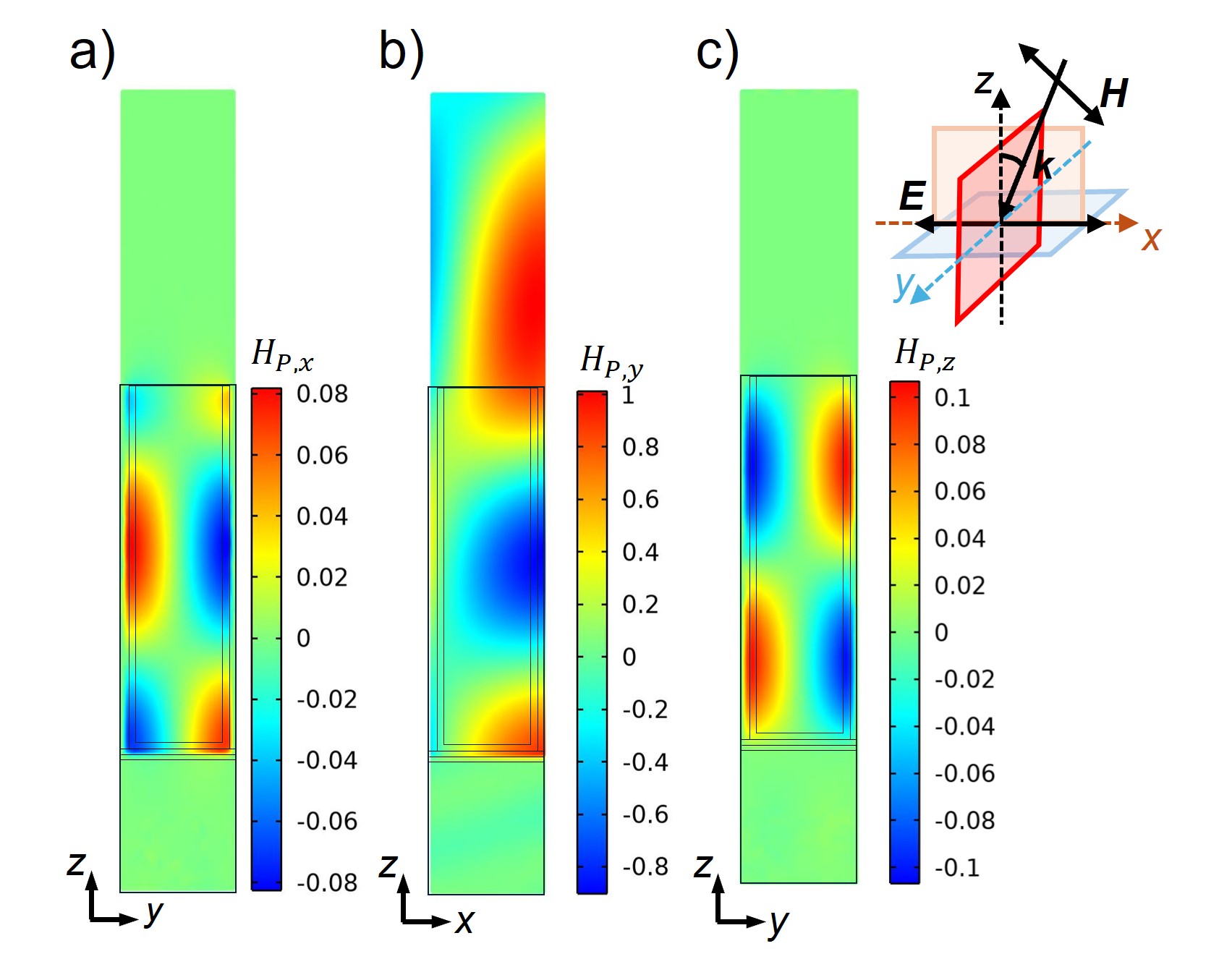}
 \caption{ Antisymmetric ENZ modes generated in the large porous hexagonal unit cell. a)-c) Normalized magnetic field intensity distributions~associated with the ENZ modes induced by the s-polarized optical beam at oblique incident angle of $\theta $ = 65 deg. }
  \label{fig:S3}
\end{figure}

\section{Numerical modelling of the optical forces in the metallic regime}

In metallic metamaterials formed from closely packed nanostructures, the cavity resonance modes commonly get modulated by the coupling of in-plane plasmon resonances within the array in response to the s-polarized light and, excitation of the longitudinal plasmon modes\label{ref-012} by p-polarized light \cite{doherty2013surface}, \cite{huang2017analytical}, \cite{lyvers2008gold}. By transition to metallic, ITO thin film still shows moderately low imaginary epsilon compared to noble metals making use of the near zero properties still plausible. Impact of metallic response of ITO thin film in the designed nanomechanical structure are numerical presented at the wavelength of $\lambda _{0}=$ 2100 nm. Optical forces are shown in Figure S4 a at different optical configurations. At this supposed wavelength, the ITO-based pore template (as the effective medium) is given the refractive indices of $n_{o}$ = 2.26 + 2.3i and $n_{e}$ = 0.63 + 0.32i for the in-plane and out-of-plane optical responses, respectively. The low extinction coefficient associated to the extraordinary wave assures low loss response in the template, and enables excitation of the long-range (low-attenuation) plasmon modes in response to the p-polarized beam in the metamaterial volume (See Figure S5 a-b). Here, negative sign of the real part of ITO thin film permittivity (with the value of Re\{$\epsilon _{ITO}$\} = - 4.5) satisfies the condition of surface plasmon polariton (SPP) mode excitation \cite{raether2006surface}, \cite{zayats2005nano-optics} at the border of ITO thin layer with the host dielectric template (made of alumina) with the higher refractive index \cite{bouhelier2001plasmon}, as Re$\left(\epsilon _{ITO}+\epsilon _{h}\right)< 0$ holds, where $\epsilon _{h}$ is the permittivity of the host dielectric template. As seen from Figure S5 c-e and Figure S5 f, high-attenuation (highly confined) SPPs modes are excited in the plan of incidence at s-polarization and at normal optical incidence, respectively. 

Here, inside templates, the optical forces are governed by the cavity modes of third order being modulated by the plasmonic response of the system (see Figure S4 b-d). The induced plasmonic field at each optical configuration has same non-zero components as the previous case supported by the structural design of the template in analogy to the MIM waveguide, but with reduces amplitude distributions (shown in Figure S5).  In this regime, at normal incidence, electric dipole induced within the nanoparticles is along x-axis with zero axial component preventing the dipole interaction with its own retarded field. In addition, negligible imaginary part of nanoparticle polarizability, Im$[\alpha _{NP}]$, which is about $10^{-5}$ smaller than the real part, makes the scattering contribution in the in-plane force almost zero, hance $F_{opt,x}$ vanishes \cite{petrov2016surface} (shown with the red dotted-line plot in Figure S4 a).  At oblique incidence, by reducing the in-plane coupling of dipole-to-substrate effect \cite{petrov2016surface}, the transversal optical forces ($F_{opt,x}$) act repulsive at any distance $d$, while growing in magnitude and reaching to their maximum values outside the templates. These forces can, then eventually, strongly sweep away the nanoparticles from the region above the template. 

Strong in-plane plasmonic response of the template generates strong attractive axial optical force  well above the baseline (i.e., the pore bottom) at normal incidence. Here, strong attractive axial force $F_{opt,z}$ is obtained from the major contribution of $F_{zx}$ in competition with $F_{zz}$ (being always repulsive). By switching to oblique incidence, the $F_{opt,z}$ is only significant in magnitude near the border and above the template due to the high loss in the template, while remaining weaker than under normal incidence. These results point to a new method for tuning optical forces between attractive and repulsive regimes using two normally incident beams at 1336 nm and 2100 nm, which merits further investigation.

\begin{figure}
\centering
  \includegraphics[width=.7\linewidth]{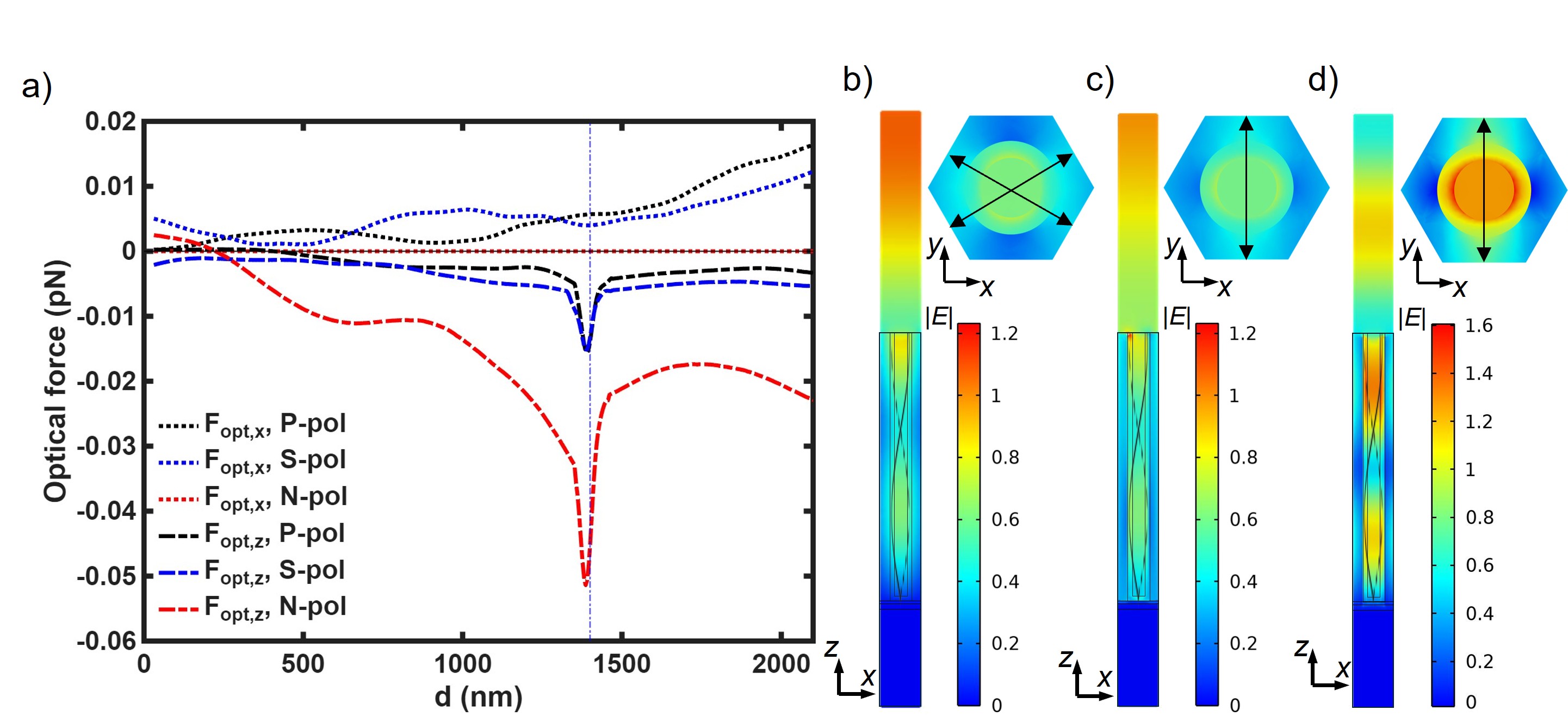}
 \caption{~ Metallic response modulating
 optical force components of $F_{opt,x}$ and $F_{opt,z}$ acting on the polystyrene nanoparticle are shown as the function of incident beam polarization with dotted-lines and dash-dotted lines, respectively in a). Investigations are performed at the wavelength~${\lambda}$\textsubscript{0} = 2100{ nm} in the metallic regime. The associated cross-sectional views of the optical field distributions in the unit cell in the \textit{xz}- and \textit{xy}-plane are shown in b) for the p-polarization, c) for the s-polarization, and d) for the~normally incident beam. The oblique incident beam is assumed at 65$^{\circ}$. }
  \label{fig:S4}
\end{figure}

\begin{figure}[h]
\centering
  \includegraphics[width=.6\linewidth]{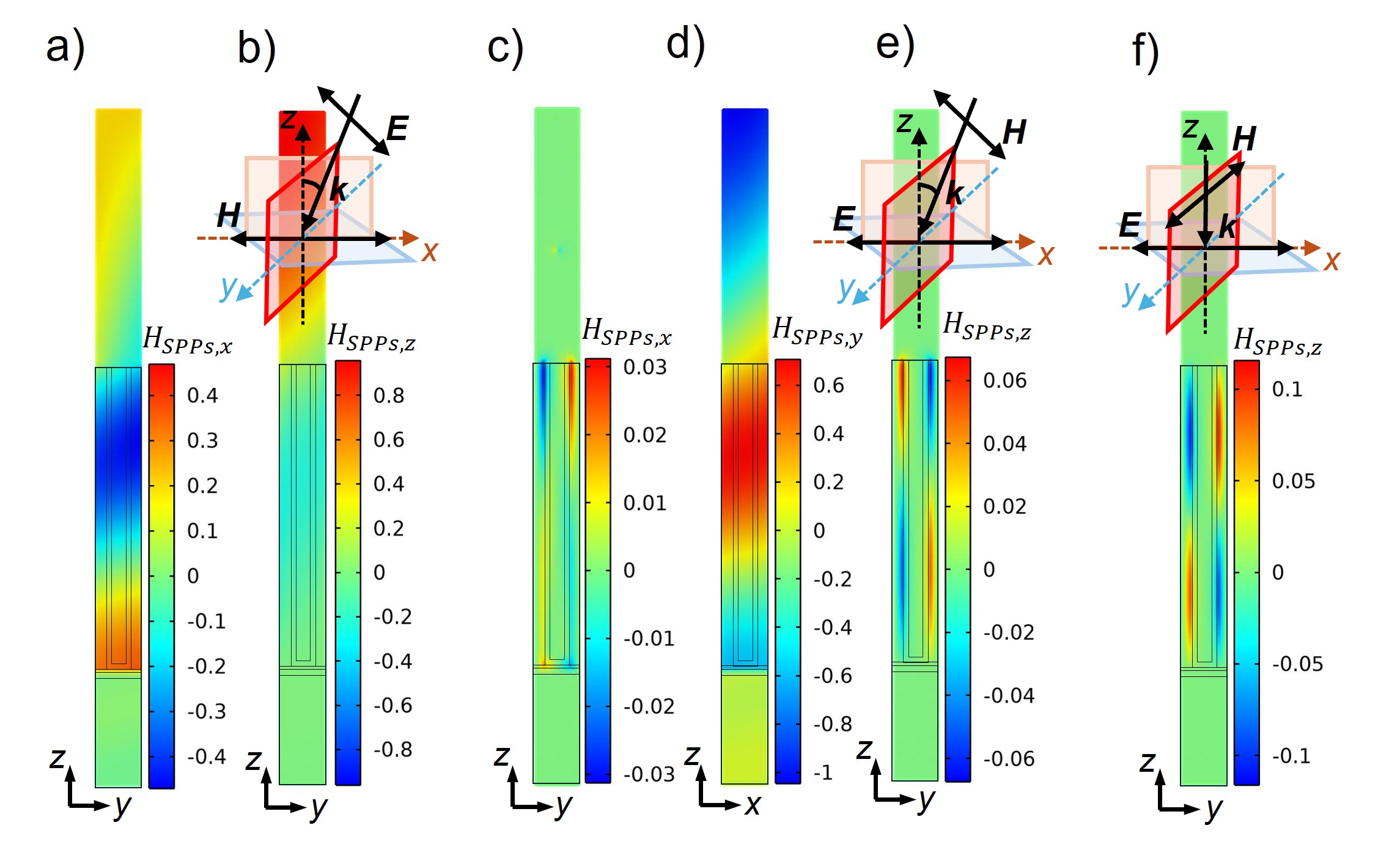}
\caption{~Excitation of SPP modes in the ITO-based pore metamaterial in the metallic regime. Normalized magnetic field intensity distributions at a)\textendash{}b) incident p-polarized beam, c)-e) incident s-polarized beam, and f) normal incidence, respectively, shown at $\lambda _{0}$ = 2100 nm. ~}
  \label{fig:S5}
\end{figure}

\section{Investigation of lateral optical forces acting on the nanoparticle}
Impact of incident beam polarization on the \textit{x}-component of the total optical force acting on the polystyrene nanoparticle, and the associated potential energy within the ITO structured metamaterials (with the W thin layer removed) are shown in Figure S6.

Inside the pore structures, trapping points related to the transverse plane are again governed by the~formation of cavity resonance modes.~In this case, very weak potential energies are obtained compared to the axial components, suggesting less stable lateral trapping of nanoparticles \cite{sun2024tunable}. Detailed investigations show that, at normal incidence, except for the trap point near the bottom (at~$d$ ${\approx}$ 279 nm), transverse trapping is not stable due to its associated positive potential energy. However, for s- and p-polarization, multiple, very weak trapping sites can appear inside the pore structures. Above the template, under the s-polarized beam, nanoparticles are free to move laterally (with a positive, nearly constant potential energy). However, for the  p-polarized beam, they can become laterally trapped near and above the pore template, governed by the negative, nearly constant potential energy.

\begin{figure}[h]

\centering
  \includegraphics[width=1 \linewidth]{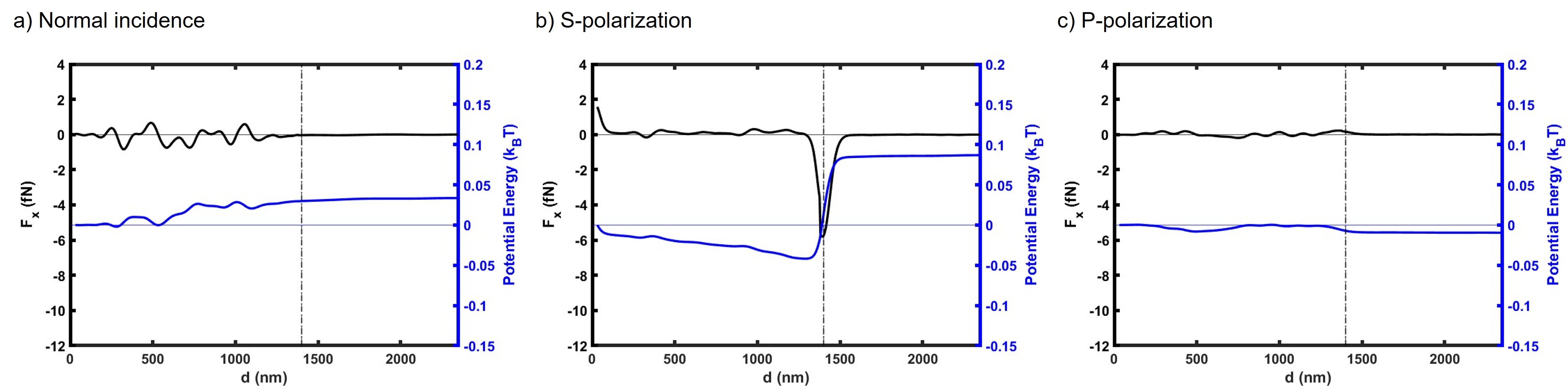}
\caption{The \textit{x}-component of the total optical force acting on the polystyrene nanoparticle, and the associated potential energy in the ITO structured metamaterials at a) normal incidence, b) - c) oblique incidence of 65 deg for the s- and p-polarized beam are presented, respectively. The W thin layer is discarded from the substrate. }
  \label{fig:S6}
\end{figure}
\clearpage

\section{Associated potential energies to the axial optical force in the W-equipped structure}

\begin{figure}[h]
\centering
  \includegraphics[width=.75\linewidth]{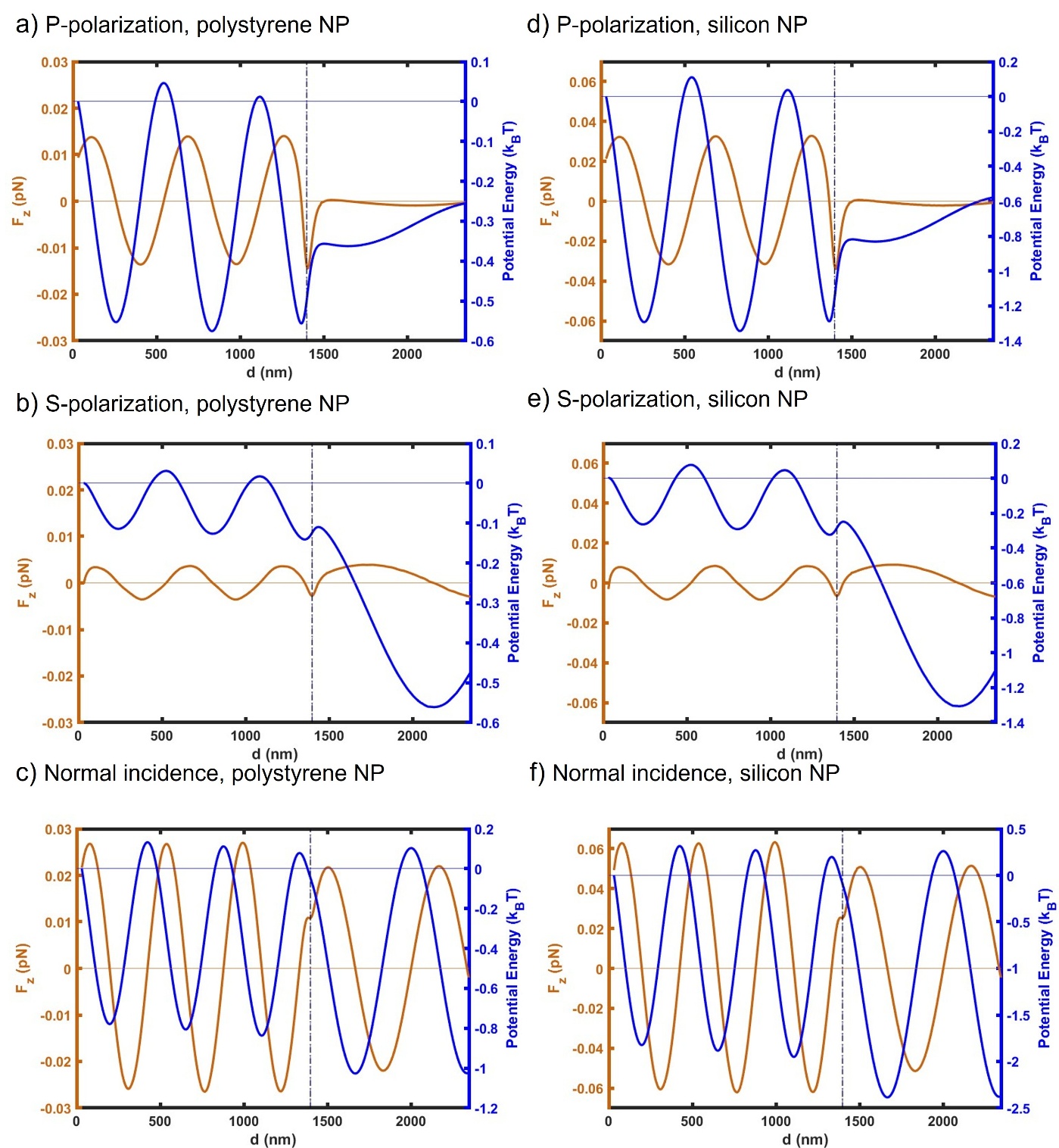}
\caption{The axial component (i.e., z) of the total optical forces and their corresponding potential energies are shown in brown and blue-color, respectively for a)-c) the polystyrene nanoparticle, and for d)-f) the silicon nanoparticle in the ITO pore template, respectively. At oblique incidence a) and d) with the p-polarization, and b) and e) with the s-polarization, and c) and f) at normal incidence, respectively. Optical responses are additionally modulated by the plasmonic response of the W thin layer in the substrate.}
  \label{fig:S7}
\end{figure}

\printbibliography

@article{ashkin1971optical,
  author  = {Ashkin, A. and Dziedzic, J. M.},
  title   = {Optical levitation by radiation pressure},
  journal = {Applied Physics Letters},
  year    = {1971},
  volume  = {19},
  number  = {8},
  pages   = {283--285},
  doi     = {10.1063/1.1653890}
}

@article{ashkin1976optical,
  author  = {Ashkin, A. and Dziedzic, J. M.},
  title   = {Optical levitation in high vacuum},
  journal = {Applied Physics Letters},
  year    = {1976},
  volume  = {28},
  number  = {6},
  pages   = {333--335},
  doi     = {10.1063/1.88867}
}

@article{rodriguez2014electric,
  author  = {Rodr{\'\i}guez-Fortu{\~n}o, F. J. and Vakil, A. and Engheta, N.},
  title   = {Electric levitation using $\epsilon$-near-zero metamaterials},
  journal = {Physical Review Letters},
  year    = {2014},
  volume  = {112},
  number  = {3},
  pages   = {033902},
  doi     = {10.1103/PhysRevLett.112.033902}
}

@article{liberal2017near,
  author  = {Liberal, I. and Engheta, N.},
  title   = {Near-zero refractive index photonics},
  journal = {Nature Photonics},
  year    = {2017},
  volume  = {11},
  number  = {3},
  pages   = {149--158},
  doi     = {10.1038/nphoton.2016.275}
}

@article{mahmoud2014wave,
  author  = {Mahmoud, A. M. and Engheta, N.},
  title   = {Wave--matter interactions in epsilon- and mu-near-zero structures},
  journal = {Nature Communications},
  year    = {2014},
  volume  = {5},
  number  = {1},
  pages   = {5638},
  doi     = {10.1038/ncomms6638}
}

@article{wu2021epsilon,
  author  = {Wu, J. and Xie, Z. T. and Sha, Y. and Fu, H. Y. and Li, Q.},
  title   = {Epsilon-near-zero photonics: infinite potentials},
  journal = {Photonics Research},
  year    = {2021},
  volume  = {9},
  number  = {8},
  pages   = {1616--1644},
  doi     = {10.1364/PRJ.427275}
}

@article{gray2025building,
  author  = {Gray, S. K. and Hong, Y. and Nicholls, D. P.},
  title   = {Building epsilon near zero materials from layered uniaxial metamaterials},
  journal = {Optics Express},
  year    = {2025},
  volume  = {33},
  number  = {1},
  pages   = {1329--1344},
  doi     = {10.1364/OE.529874}
}

@article{fomra2024nonlinear,
  author  = {Fomra, D. and Ball, A. and Saha, S. and Wu, J. and Sojib, M. and Agrawal, A. and Kinsey, N.},
  title   = {Nonlinear optics at epsilon near zero: From origins to new materials},
  journal = {Applied Physics Reviews},
  year    = {2024},
  volume  = {11},
  number  = {1},
  pages   = {011401},
  doi     = {10.1063/5.0179524}
}

@article{habibpourmoghadam2020photorefractive,
  author  = {Habibpourmoghadam, A.},
  title   = {Photorefractive effect in {NLC} cells caused by anomalous electrical properties of {ITO} electrodes},
  journal = {Crystals},
  year    = {2020},
  volume  = {10},
  number  = {10},
  pages   = {900},
  doi     = {10.3390/cryst10100900}
}

@article{ray1983properties,
  author  = {Ray, S. and Banerjee, R. and Basu, N. and Batabyal, A. K. and Barua, A. K.},
  title   = {Properties of tin doped indium oxide thin films prepared by magnetron sputtering},
  journal = {Journal of Applied Physics},
  year    = {1983},
  volume  = {54},
  number  = {6},
  pages   = {3497--3501},
  doi     = {10.1063/1.332238}
}

@article{agura2003low,
  author  = {Agura, H. and Suzuki, A. and Matsushita, T. and Aoki, T. and Okuda, M.},
  title   = {Low resistivity transparent conducting {Al}-doped {ZnO} films prepared by pulsed laser deposition},
  journal = {Thin Solid Films},
  year    = {2003},
  volume  = {445},
  number  = {2},
  pages   = {263--267},
  doi     = {10.1016/S0040-6090(03)01076-1}
}

@article{park2006effects,
  author  = {Park, S. M. and Ikegami, T. and Ebihara, K.},
  title   = {Effects of substrate temperature on the properties of {Ga}-doped {ZnO} by pulsed laser deposition},
  journal = {Thin Solid Films},
  year    = {2006},
  volume  = {513},
  number  = {1--2},
  pages   = {90--94},
  doi     = {10.1016/j.tsf.2005.12.057}
}

@article{yu2016defects,
  author  = {Yu, K. M. and Detert, D. M. and Chen, G. and Zhu, W. and Liu, C. and Grankowska, S. and Walukiewicz, W.},
  title   = {Defects and properties of cadmium oxide based transparent conductors},
  journal = {Journal of Applied Physics},
  year    = {2016},
  volume  = {119},
  number  = {18},
  pages   = {185301},
  doi     = {10.1063/1.4948430}
}

@article{runnerstrom2017epsilon,
  author  = {Runnerstrom, E. L. and Kelley, K. P. and Sachet, E. and Shelton, C. T. and Maria, J. P.},
  title   = {Epsilon-near-zero modes and surface plasmon resonance in fluorine-doped cadmium oxide thin films},
  journal = {ACS Photonics},
  year    = {2017},
  volume  = {4},
  number  = {8},
  pages   = {1885--1892},
  doi     = {10.1021/acsphotonics.7b00427}
}

@article{herzog2024oxygen,
  author  = {Herzog, T. and Habibpourmoghadam, A. and Locmelis, S. and Cala Lesina, A. and Polarz, S.},
  title   = {Oxygen Vacancy Controlled Hyperbolic Metamaterial Based on Indium Tin Oxide ({ITO}) Nanotubes with Switchable Optical Properties},
  journal = {Advanced Functional Materials},
  year    = {2024},
  volume  = {34},
  number  = {45},
  pages   = {2407552},
  doi     = {10.1002/adfm.202407552}
}

@article{jia2021broadband,
  author  = {Jia, W. and Liu, M. and Lu, Y. and Feng, X. and Wang, Q. and Zhang, X. and Han, J.},
  title   = {Broadband terahertz wave generation from an epsilon-near-zero material},
  journal = {Light: Science \& Applications},
  year    = {2021},
  volume  = {10},
  number  = {1},
  pages   = {11},
  doi     = {10.1038/s41377-020-00434-6}
}

@book{tinkham2004introduction,
  author    = {Tinkham, M.},
  title     = {Introduction to Superconductivity: Second Edition},
  series    = {Dover Books on Physics},
  publisher = {Dover Publications},
  year      = {2004},
  address   = {New York},
  volume    = {I}
}

@article{kiasat2023epsilon,
  author  = {Kiasat, Y. and Donato, M. G. and Hinczewski, M. and ElKabbash, M. and Letsou, T. and Saija, R. and Engheta, N.},
  title   = {Epsilon-near-zero (ENZ)-based optomechanics},
  journal = {Communications Physics},
  year    = {2023},
  volume  = {6},
  number  = {1},
  pages   = {69},
  doi     = {10.1038/s42005-023-01155-5}
}

@article{newman2015ferrell,
  author  = {Newman, W. D. and Cortes, C. L. and Atkinson, J. and Pramanik, S. and DeCorby, R. G. and Jacob, Z.},
  title   = {Ferrell--Berreman modes in plasmonic epsilon-near-zero media},
  journal = {ACS Photonics},
  year    = {2015},
  volume  = {2},
  number  = {1},
  pages   = {2--7},
  doi     = {10.1021/ph500230d}
}

@article{campione2015theory,
  author  = {Campione, S. and Brener, I. and Marquier, F.},
  title   = {Theory of epsilon-near-zero modes in ultrathin films},
  journal = {Physical Review B},
  year    = {2015},
  volume  = {91},
  number  = {12},
  pages   = {121408},
  doi     = {10.1103/PhysRevB.91.121408}
}

@article{gong2023effect,
  author  = {Gong, T. and Liberal, I. and Spreng, B. and Camacho, M. and Engheta, N. and Munday, J. N.},
  title   = {Effect of epsilon-near-zero modes on the {Casimir} interaction between ultrathin films},
  journal = {Physical Review Letters},
  year    = {2023},
  volume  = {130},
  number  = {19},
  pages   = {196901},
  doi     = {10.1103/PhysRevLett.130.196901}
}

@article{alu2007epsilon,
  author  = {Alu, A. and Silveirinha, M. G. and Salandrino, A. and Engheta, N.},
  title   = {Epsilon-near-zero metamaterials and electromagnetic sources: Tailoring the radiation phase pattern},
  journal = {Physical Review B},
  year    = {2007},
  volume  = {75},
  number  = {15},
  pages   = {155410},
  doi     = {10.1103/PhysRevB.75.155410}
}

@article{casimir1948attraction,
  author  = {Casimir, H. B. G.},
  title   = {On the attraction between two perfectly conducting plates},
  journal = {Proceedings of the Koninklijke Nederlandse Akademie van Wetenschappen},
  year    = {1948},
  volume  = {51},
  pages   = {793--804}
}

@article{intravaia2007role,
  author  = {Intravaia, F. and Henkel, C. and Lambrecht, A.},
  title   = {Role of surface plasmons in the {Casimir} effect},
  journal = {Physical Review A},
  year    = {2007},
  volume  = {76},
  number  = {3},
  pages   = {033820},
  doi     = {10.1103/PhysRevA.76.033820}
}

@article{henkel2004coupled,
  author  = {Henkel, C. and Joulain, K. and Mulet, J. P. and Greffet, J. J.},
  title   = {Coupled surface polaritons and the {Casimir} force},
  journal = {Physical Review A},
  year    = {2004},
  volume  = {69},
  number  = {2},
  pages   = {023808},
  doi     = {10.1103/PhysRevA.69.023808}
}

@article{dionne2006plasmon,
  author  = {Dionne, J. A. and Sweatlock, L. A. and Atwater, H. A. and Polman, A.},
  title   = {Plasmon slot waveguides: Towards chip-scale propagation with subwavelength-scale localization},
  journal = {Physical Review B},
  year    = {2006},
  volume  = {73},
  number  = {3},
  pages   = {035407},
  doi     = {10.1103/PhysRevB.73.035407}
}

@article{mcmillan2005transverse,
  author  = {McMillan, B. G. and Berlouis, L. E. and Cruickshank, F. R. and Pugh, D. and Brevet, P. F.},
  title   = {Transverse and longitudinal surface plasmon resonances of a hexagonal array of gold nanorods embedded in an alumina matrix},
  journal = {Applied Physics Letters},
  year    = {2005},
  volume  = {86},
  number  = {21},
  pages   = {213107},
  doi     = {10.1063/1.1935579}
}

@book{fletcher2012physics,
  author    = {Fletcher, N. H. and Rossing, T. D.},
  title     = {The Physics of Musical Instruments},
  publisher = {Springer Science \& Business Media},
  year      = {2012},
  edition   = {2nd}
}

@article{doherty2013surface,
  author  = {Doherty, M. D. and Murphy, A. and Pollard, R. J. and Dawson, P.},
  title   = {Surface-Enhanced Raman Scattering from Metallic Nanostructures: Bridging the Gap between the Near-Field and Far-Field Responses},
  journal = {Physical Review X},
  year    = {2013},
  volume  = {3},
  number  = {1},
  pages   = {011001},
  doi     = {10.1103/PhysRevX.3.011001}
}

@article{huang2017analytical,
  author  = {Huang, Y. and Zhang, X. and Li, J. and Ma, L. and Zhang, Z.},
  title   = {Analytical plasmon dispersion in subwavelength closely spaced {Au} nanorod arrays from planar metal--insulator--metal waveguides},
  journal = {Journal of Materials Chemistry C},
  year    = {2017},
  volume  = {5},
  number  = {24},
  pages   = {6079--6085},
  doi     = {10.1039/C7TC01458A}
}

@article{lyvers2008gold,
  author  = {Lyvers, D. P. and Moon, J. M. and Kildishev, A. V. and Shalaev, V. M. and Wei, A.},
  title   = {Gold nanorod arrays as plasmonic cavity resonators},
  journal = {ACS Nano},
  year    = {2008},
  volume  = {2},
  number  = {12},
  pages   = {2569--2576},
  doi     = {10.1021/nn800568d}
}

@article{aftab2024surface,
  author  = {Aftab, M. and Mansha, M. S. and Iqbal, T. and Farooq, M.},
  title   = {Surface plasmon excitation: theory, configurations, and applications},
  journal = {Plasmonics},
  year    = {2024},
  volume  = {19},
  number  = {4},
  pages   = {1701--1719},
  doi     = {10.1007/s11468-024-02158-7}
}

@article{ruiz2020wavelength,
  author  = {Ruiz, A. and Angulo, C. V. and Hernandez-Fuentes, I. O.},
  title   = {Wavelength sensitivity of indium tin oxide on surface plasmon resonance angles},
  journal = {Turkish Journal of Electrical Engineering and Computer Sciences},
  year    = {2020},
  volume  = {28},
  number  = {5},
  pages   = {2483--2492},
  doi     = {10.3906/elk-2005-103}
}

@article{javani2016real,
  author  = {Javani, M. H. and Stockman, M. I.},
  title   = {Real and imaginary properties of epsilon-near-zero materials},
  journal = {Physical Review Letters},
  year    = {2016},
  volume  = {117},
  number  = {10},
  pages   = {107404},
  doi     = {10.1103/PhysRevLett.117.107404}
}

@article{herzog2025dynamic,
  author  = {Herzog, T. and Habibpourmoghadam, A. and Pannewitz, N. and Krysiak, Y. and Morales, I. and Locmelis, S. and Polarz, S.},
  title   = {Dynamic Modulation of Coupled Plasmon Resonances in Antimony-Doped Tin Oxide Nanorod Metamaterial by Charge Carrier Injection},
  journal = {Nano Letters},
  year    = {2025},
  volume  = {25},
  number  = {21},
  pages   = {8628--8635},
  doi     = {10.1021/acs.nanolett.5c02158}
}

@article{petrov2016surface,
  author  = {Petrov, M. I. and Sukhov, S. V. and Bogdanov, A. A. and Shalin, A. S. and Dogariu, A.},
  title   = {Surface plasmon polariton assisted optical pulling force},
  journal = {Laser \& Photonics Reviews},
  year    = {2016},
  volume  = {10},
  number  = {1},
  pages   = {116--122},
  doi     = {10.1002/lpor.201500156}
}

@article{enoch2002metamaterial,
  author  = {Enoch, S. and Tayeb, G. and Sabouroux, P. and Gu{\'e}rin, N. and Vincent, P.},
  title   = {A metamaterial for directive emission},
  journal = {Physical Review Letters},
  year    = {2002},
  volume  = {89},
  number  = {21},
  pages   = {213902},
  doi     = {10.1103/PhysRevLett.89.213902}
}

@article{chen2023advances,
  author  = {Chen, X. and Chen, J. and Zhou, J. and Dai, X. and Peng, Y. and Zhong, Y. and Shao, Y.},
  title   = {Advances in inorganic nanoparticles trapping stiffness measurement: A promising tool for energy and environmental study},
  journal = {Energy Reviews},
  year    = {2023},
  volume  = {2},
  number  = {2},
  pages   = {100018},
  doi     = {10.1016/j.enrev.2023.100018}
}

@article{sun2024tunable,
  author  = {Sun, C. and Pi, H. and Kiang, K. S. and Georgescu, T. S. and Ou, J. Y. and Ulbricht, H. and Yan, J.},
  title   = {Tunable on-chip optical traps for levitating particles based on single-layer metasurface},
  journal = {Nanophotonics},
  year    = {2024},
  volume  = {13},
  number  = {15},
  pages   = {2791--2801},
  doi     = {10.1515/nanoph-2024-0185}
}

@article{lehmuskero2015laser,
  author  = {Lehmuskero, A. and Johansson, P. and Rubinsztein-Dunlop, H. and Tong, L. and Kall, M.},
  title   = {Laser trapping of colloidal metal nanoparticles},
  journal = {ACS Nano},
  year    = {2015},
  volume  = {9},
  number  = {4},
  pages   = {3453--3469},
  doi     = {10.1021/acsnano.5b00387}
}

@article{habibpourmoghadam2025optical,
  author  = {Habibpourmoghadam, A. and Chichkov, B. N. and Cal{\`a} Lesina, A.},
  title   = {Optical Self-Tuning of Ferroelectric Metasurfaces Infiltrated with Nematic Liquid Crystals via Photovoltaic Effect},
  journal = {Advanced Optical Materials},
  year    = {2025},
  volume  = {2500532},
  doi     = {10.1002/adom.202500532}
}

@article{berini2009long,
  author  = {Berini, P.},
  title   = {Long-range surface plasmon polaritons},
  journal = {Advances in Optics and Photonics},
  year    = {2009},
  volume  = {1},
  number  = {3},
  pages   = {484--588},
  doi     = {10.1364/AOP.1.000484}
}

@article{ivinskaya2017plasmon,
  author  = {Ivinskaya, A. and Petrov, M. I. and Bogdanov, A. A. and Shishkin, I. and Ginzburg, P. and Shalin, A. S.},
  title   = {Plasmon-assisted optical trapping and anti-trapping},
  journal = {Light: Science \& Applications},
  year    = {2017},
  volume  = {6},
  number  = {5},
  pages   = {e16258},
  doi     = {10.1038/lsa.2016.258}
}

@incollection{raether2006surface,
  author    = {Raether, H.},
  title     = {Surface plasmons on gratings},
  booktitle = {Surface Plasmons on Smooth and Rough Surfaces and on Gratings},
  year      = {2006},
  pages     = {91--116},
  publisher = {Springer Berlin Heidelberg},
  doi       = {10.1007/3-540-32588-5_5}
}

@article{zayats2005nano-optics,
  author  = {Zayats, A. V. and Smolyaninov, I. I. and Maradudin, A. A.},
  title   = {Nano-optics of surface plasmon polaritons},
  journal = {Physics Reports},
  year    = {2005},
  volume  = {408},
  number  = {3--4},
  pages   = {131--314},
  doi     = {10.1016/j.physrep.2004.11.001}
}

@book{jones2015optical,
  author    = {Jones, P. and Marag{\'o}, O. and Volpe, G.},
  title     = {Optical Tweezers},
  publisher = {Cambridge University Press},
  year      = {2015},
  doi       = {10.1017/CBO9781139022955}
}

@book{jackson2021classical,
  author    = {Jackson, J. D.},
  title     = {Classical Electrodynamics},
  publisher = {John Wiley \& Sons},
  year      = {2021},
  edition   = {3rd}
}

@article{moskalensky2021point,
  author  = {Moskalensky, A. E. and Yurkin, M. A.},
  title   = {A point electric dipole: From basic optical properties to the fluctuation--dissipation theorem},
  journal = {Reviews in Physics},
  year    = {2021},
  volume  = {6},
  pages   = {100047},
  doi     = {10.1016/j.revip.2021.100047}
}

@article{harada1996radiation,
  author  = {Harada, Y. and Asakura, T.},
  title   = {Radiation forces on a dielectric sphere in the Rayleigh scattering regime},
  journal = {Optics Communications},
  year    = {1996},
  volume  = {124},
  number  = {5--6},
  pages   = {529--541},
  doi     = {10.1016/0030-4018(95)00724-9}
}

@article{zemaneck2002simplified,
  author  = {Zem{\'a}nek, P. and Jon{\'a}{\v{s}}, A. and Li{\v{s}}ka, M.},
  title   = {Simplified description of optical forces acting on a nanoparticle in the Gaussian standing wave},
  journal = {Journal of the Optical Society of America A},
  year    = {2002},
  volume  = {19},
  number  = {5},
  pages   = {1025--1034},
  doi     = {10.1364/JOSAA.19.001025}
}

@article{zemaneck1998optical,
  author  = {Zem{\'a}nek, P. and Jon{\'a}{\v{s}}, A. and {\v{S}}r{\'a}mek, L. and Li{\v{s}}ka, M.},
  title   = {Optical trapping of Rayleigh particles using a Gaussian standing wave},
  journal = {Optics Communications},
  year    = {1998},
  volume  = {151},
  number  = {4--6},
  pages   = {273--285},
  doi     = {10.1016/S0030-4018(98)00245-8}
}

@article{habibpourmoghadam2024numerical,
  author  = {Habibpourmoghadam, A. and Xie, W. and Bessel, P. and Niebur, A. and Antanovich, A. and Dorfs, D. and Cal{\`a} Lesina, A.},
  title   = {Numerical Modeling of Transient Absorption in Hybrid Dual-Plasmonic {Au/CuS} Nanocrystals},
  journal = {The Journal of Physical Chemistry C},
  year    = {2024},
  volume  = {128},
  number  = {49},
  pages   = {21237--21244},
  doi     = {10.1021/acs.jpcc.4c06237}
}

@article{gladyshev2024fast,
  author  = {Gladyshev, S. and Pashina, O. and Proskurin, A. and Nikolaeva, A. and Sadrieva, Z. and Petrov, M. and Frizyuk, K.},
  title   = {Fast simulation of light scattering and harmonic generation in axially symmetric structures in {COMSOL}},
  journal = {ACS Photonics},
  year    = {2024},
  volume  = {11},
  number  = {2},
  pages   = {404--418},
  doi     = {10.1021/acsphotonics.3c01589}
}

@article{bouhelier2001plasmon,
  title={Plasmon optics of structured silver films},
  author={Bouhelier, A and Huser, Th and Tamaru, H and G{\"u}ntherodt, H-J and Pohl, DW and Baida, Fadi I and Van Labeke, D},
  journal={Physical Review B},
  volume={63},
  number={15},
  pages={155404},
  year={2001},
  publisher={APS}
}

@article{Barnes2006surface,
  author  = {Barnes, W. L.},
  title   = {Surface plasmon–polariton length scales: a route to sub-wavelength optics},
  journal = {Journal of optics A: pure and applied optics},
  year    = {2006},
  volume  = {8},
  number  = {4},
  pages   = {S87-S93},
  doi     = {10.1088/1464-4258/8/4/S06}
}

@article{weeber2007submicrometer,
  title={Submicrometer in-plane integrated surface plasmon cavities},
  author={Weeber, J-C and Bouhelier, Alexandre and Colas des Francs, G and Markey, Laurent and Dereux, Alain},
  journal={Nano letters},
  volume={7},
  number={5},
  pages={1352--1359},
  year={2007},
  publisher={ACS Publications}
}

@article{chin2020optical,
  title={Optical forces in silicon nanophotonics and optomechanical systems: science and applications},
  author={Chin, Lip Ket and Shi, Yuzhi and Liu, Ai-Qun},
  journal={Advanced Devices \& Instrumentation},
  year={2020},
  publisher={AAAS}
}

@article{corsetti2021optical,
  title={Optical manipulation: advances for biophotonics in the 21st century},
  author={Corsetti, Stella and Dholakia, Kishan},
  journal={Journal of Biomedical Optics},
  volume={26},
  number={7},
  pages={070602--070602},
  year={2021},
  publisher={Society of Photo-Optical Instrumentation Engineers}
}

@article{neukirch2015nano,
  title={Nano-optomechanics with optically levitated nanoparticles},
  author={Neukirch, Levi P and Vamivakas, A Nick},
  journal={Contemporary Physics},
  volume={56},
  number={1},
  pages={48--62},
  year={2015},
  publisher={Taylor \& Francis}
}

@article{marago2013optical,
  title={Optical trapping and manipulation of nanostructures},
  author={Marago, Onofrio M and Jones, Philip H and Gucciardi, Pietro G and Volpe, Giovanni and Ferrari, Andrea C},
  journal={Nature nanotechnology},
  volume={8},
  number={11},
  pages={807--819},
  year={2013},
  publisher={Nature Publishing Group UK London}
}

@article{kleine2025wavefront,
  title={Wavefront Shaping of Scattering Forces Enhances Optical Trapping of Levitated Nanoparticles},
  author={Kleine, M{\'e}lissa and Horodynski, Michael and Rotter, Stefan and Amarouchene, Yacine and Louyer, Yann and Perrin, Mathias and Bachelard, Nicolas},
  journal={Nature Communications},
  year={2025},
  publisher={Nature Publishing Group UK London}
}

@article{monterrosas2023optomechanically,
  title={Optomechanically induced optical trapping system based on photonic crystal cavities},
  author={Monterrosas-Romero, Manuel and Alavi, Seyed K and Koistinen, Ester M and Hong, Sungkun},
  journal={Optics Express},
  volume={31},
  number={12},
  pages={20398--20409},
  year={2023},
  publisher={Optica Publishing Group}
}

@article{mestres2016unraveling,
  title={Unraveling the optomechanical nature of plasmonic trapping},
  author={Mestres, Pau and Berthelot, Johann and A{\'c}imovi{\'c}, Srdjan S and Quidant, Romain},
  journal={Light: Science \& Applications},
  volume={5},
  number={7},
  pages={e16092--e16092},
  year={2016},
  publisher={Nature Publishing Group}
}

@article{afridi2026controlling,
  title={Controlling the sign of optical forces using metaoptics},
  author={Afridi, Adeel and Melo, Bruno and Meyer, Nadine and Quidant, Romain},
  journal={Nature Communications},
  year={2026},
  publisher={Nature Publishing Group UK London}
}

@article{kurokawa2007metal,
  title={Metal-insulator-metal plasmon nanocavities: Analysis of optical properties},
  author={Kurokawa, Yoichi and Miyazaki, Hideki T},
  journal={Physical Review B—Condensed Matter and Materials Physics},
  volume={75},
  number={3},
  pages={035411},
  year={2007},
  publisher={APS}
}

@book{kleman2003soft,
  title={Soft matter physics: an introduction},
  author={Kleman, Maurice and Lavrentovich, Oleg D},
  year={2003},
  publisher={Springer}
}

@article{fleck1983beam,
  title={Beam propagation in uniaxial anisotropic media},
  author={Fleck Jr, JA and Feit, MD},
  journal={Journal of the Optical Society of America},
  volume={73},
  number={7},
  pages={920--926},
  year={1983},
  publisher={Optical Society of America}
}

@article{feigenbaum2010unity,
  title={Unity-order index change in transparent conducting oxides at visible frequencies},
  author={Feigenbaum, Eyal and Diest, Kenneth and Atwater, Harry A},
  journal={Nano letters},
  volume={10},
  number={6},
  pages={2111--2116},
  year={2010},
  publisher={ACS Publications}
}

@article{wang2026advances,
  title={Advances in optical nanopore sensors for high-sensitivity single-molecule detection},
  author={Wang, Xinyu and He, Tixi and Chen, Yunfei and Zhang, Yin},
  journal={Biomedical Instrumentation},
  pages={100050},
  year={2026},
  publisher={Elsevier}
}

\end{refsection}

\end{document}